\documentclass[10pt]{article}
\usepackage{amsmath,amssymb,amsthm,bm}
\usepackage[T1]{fontenc}
\usepackage{lmodern}
\usepackage{microtype}
\usepackage{hyperref}

\newcommand{\p}{\partial}
\newcommand{\dd}{\mathrm{d}}
\newcommand{\R}{\mathbb{R}}
\newcommand{\LL}{\mathcal{L}}
\newcommand{\HH}{\mathcal{H}}
\newcommand{\hH}{\hat{\mathcal{H}}}
\newcommand{\Ric}{\mathrm{Ric}}
\newcommand{\leb}{\mathrm{L}^n}
\newcommand{\Lie}{\mathfrak{L}}

\newcommand{\Id}{\mathrm{Id}}

\newtheorem{theorem}{Theorem}[section]

\newtheorem{lemma}[theorem]{Lemma}
\newtheorem{proposition}[theorem]{Proposition}
\theoremstyle{definition}

\theoremstyle{remark}
\newtheorem{remark}[theorem]{Remark}
\numberwithin{equation}{section}
\begin{document}
\title{Null maximum principle and null splitting theorem\\ in Finsler spacetimes}
\author{E. Minguzzi\footnote{Dipartimento di Matematica, Universit\`a degli Studi di Pisa, Via B. Pontecorvo 5, I-56127 Pisa, Italy. E-mail: ettore.minguzzi@unipi.it}}
\date{}
\maketitle

\begin{abstract}
\noindent We prove a null maximum principle for $C^0$ null hypersurfaces in Finsler spacetimes, by using the cylinder technique developed in a previous paper by the author for the area theorem. We deduce the null splitting theorem: under the null convergence condition and null geodesic completeness, every lightlike line is contained in a closed, achronal, totally geodesic null hypersurface, which is ruled by lightlike lines and is as regular as the Legendre map. No causality condition is assumed. If the spacetime is smooth and globally hyperbolic, the hypersurface, endowed with the induced degenerate metric, splits as the product of a null line and a Riemannian manifold. We also obtain the weighted (Bakry-\'Emery) versions of these theorems, under the corresponding convergence and $\epsilon$-completeness conditions, for direction-dependent weights and effective dimension $N\in(-\infty,1]\cup[n,+\infty]$, where $n+1$ is the spacetime dimension. For smooth data we show that a direction-dependent weight can be absorbed into a modification of the Finsler Lagrangian which preserves the future causal cones. This reduces the weighted null maximum principle and, for $\epsilon=0$, the weighted null splitting theorem to the unweighted ones, and it explains the occurrence of totally umbilic hypersurfaces in the borderline case $N=1$.
\end{abstract}

\section{Introduction}

Galloway's null splitting theorem \cite{galloway00} states that in a null geodesically complete spacetime satisfying the null convergence condition every null line is contained in a smooth, closed, achronal, totally geodesic null hypersurface. It has been applied to characterize the Minkowski and de Sitter spacetimes through the existence of null lines \cite{galloway02,galloway07}, and to restrict the topology of the conformal boundary \cite{andersson02}. Its proof rests on a maximum principle for $C^0$ null hypersurfaces, which in turn is based on the strong maximum principle for quasi-linear elliptic equations obtained by Andersson, Galloway and Howard \cite{andersson98}. In this work we prove the null maximum principle and the null splitting theorem in Finsler spacetimes. We use the cylinder technique introduced in \cite{minguzzi14d} for the area theorem, which was applied to the null maximum principle of Lorentzian geometry in \cite{minguzzi26bartnik}, and which has been extended to Lorentz-Finsler geometry in \cite{reghyp}. We refer to \cite{woolgar18,ling25} for the null splitting theorem in weighted Lorentzian spacetimes, and to \cite{ketterer24,cavalletti25} for the characterization of the null convergence condition, also in weighted form, through optimal transport, with applications to the area theorem.

In the timelike case the Lorentzian splitting theorem was proved by Eschenburg \cite{eschenburg88}, Galloway \cite{galloway89} and Newman \cite{newman90}. A proof which uses the elliptic $p$-d'Alembertian has been given in \cite{braun26}. Weighted versions can be found in \cite{case10,woolgar16,woolgar18}. In the positive definite Finslerian setting, a splitting theorem under non-negative weighted Ricci curvature was obtained by Ohta \cite{ohta15}. Splitting theorems for weighted Finsler spacetimes have also been obtained. The first result, by Lu, Ohta and the author \cite{lu23}, concerns Berwald spacetimes which satisfy a metrizability condition. Subsequently, Caponio, Ohanyan and Ohta \cite{caponio26} removed the Berwald and metrizability assumptions in the timelike geodesically complete case, by using again the $p$-d'Alembertian: under the timelike curvature and weighted completeness hypotheses of \cite[Thm.\ 1.1]{caponio26}, a Finsler spacetime which contains a complete timelike line splits diffeomorphically as a product $\R\times\Sigma$. The splitting is isometric with respect to the Lorentzian metric $g_{\nabla(-b_\eta)}$, where $b_\eta$ is the Busemann function of the line $\eta$, and in the Berwald case the translations along $\R$ are isometries of the Finsler spacetime. The present work deals with the null counterpart of these results. It uses different methods, and no Berwald condition is needed.

We use the notations of \cite{reghyp}, recalled in Section \ref{pre}. In particular, $M$ has dimension $n+1$, $n\ge2$,\footnote{The symbol $n$ will also denote a lightlike vector field; no confusion should arise.} $\LL$ is the Finsler Lagrangian (in Beem's sense \cite{beem70}, see \cite{javaloyes20} for a discussion of the definition of Finsler spacetime), and $\ell\colon v\mapsto g_v(v,\cdot)$ is the Legendre map. The {\em null convergence condition} is $\Ric(v)\ge0$ for every future-directed lightlike $v$. It is the condition used in the Finslerian version of Penrose's singularity theorem \cite{aazami16,minguzzi15}. The lightlike geodesics represent the light rays, and they satisfy Fermat's principle \cite{perlick06}. In Finsler geometry there are several inequivalent notions of totally geodesic hypersurface, see the comments and the references in \cite[Sect.\ 4]{minguzzi26d}. In this work we use that introduced by the author in \cite{minguzzi26d} for null hypersurfaces: a $C^2$ null hypersurface with lightlike tangent field $n$ is {\em totally geodesic} if it satisfies the equivalent conditions of \cite[Prop.\ 4.1, Def.\ 4.2]{minguzzi26d}: the null Weingarten map $b$ vanishes; equivalently $\Lie_n\hat g=0$, where $\hat g=g_n|_{TS\times TS}$; equivalently $D_Xn=\omega(X)n$ for every $X\in TS$ and some 1-form $\omega$ on $S$. For Lorentzian metrics this is the usual notion \cite{kupeli87,duggal96}. This is precisely the property obtained in the rigidity statements: in the null maximum principle and in the null splitting theorem proved below, and in the study of compact Cauchy horizons based on the area theorem \cite{reghyp}. The validity of these results, in the same form as in the Lorentzian case, confirms that the adopted notion of totally geodesic null hypersurface is the correct one for Lorentz-Finsler geometry and for Finslerian gravity.

A {\em $C^0$ future null hypersurface} (past horizon) is a locally achronal topological hypersurface $H$ such that for every $p\in H$ and every neighborhood $U\ni p$ in which $H$ is achronal there is $q\in J^+(p,U)\cap H$, $q\neq p$ \cite[Def.\ 1]{minguzzi14d}. $C^0$ past null hypersurfaces are defined dually. Already in the Lorentzian case these hypersurfaces can be non-differentiable on a dense set \cite{chrusciel98}. The expansion $\theta$ of these hypersurfaces is defined almost everywhere (Section \ref{exps}). We always compute it with respect to {\em future-directed} lightlike tangent vectors, for both types of hypersurface. Its sign does not depend on their normalization.

\begin{theorem}[Null maximum principle] \label{max}
Let $\ell\in C^{k,\alpha}$ with $2\le k<\infty$, $0<\alpha<1$, and let $\ell\in C^{2,1}$ if $k=2$. Let $S_1$ be a $C^0$ future null hypersurface and $S_2$ a $C^0$ past null hypersurface such that
\begin{itemize}
\item[(i)] $S_1$ and $S_2$ meet at $p$, and near $p$ the hypersurface $S_2$ lies to the future side of $S_1$;
\item[(ii)] $\theta_1\ge0$ almost everywhere on $S_1$ and $\theta_2\le0$ almost everywhere on $S_2$.
\end{itemize}
Then there is a neighborhood $O$ of $p$ such that $S_1\cap O=S_2\cap O$. This set is a $C^{k,\alpha}$ null hypersurface (smooth, analytic if so is $\LL$) with $\theta=0$. If the null convergence condition holds and $k\ge3$, it is totally geodesic, and in this case the values $\alpha=0,1$ are also allowed.
\end{theorem}

In (i) we mean that $S_1$ is achronal in some neighborhood $O'$ of $p$ and that $S_2\cap O'\subset J^+(S_1\cap O',O')$. A {\em lightlike line} is an inextendible achronal lightlike geodesic.

\begin{theorem}[Null splitting theorem] \label{split}
Let $(M,\LL)$ be a Finsler spacetime with $\ell\in C^3$ which satisfies the null convergence condition. Let $\eta$ be a lightlike line. Suppose that the future-inextendible lightlike geodesics contained in $\p I^-(\eta)$ are future complete and that the past-inextendible lightlike geodesics contained in $\p I^+(\eta)$ are past complete (e.g.\ $(M,\LL)$ is null geodesically complete). Then the connected components of $\p I^-(\eta)$ and $\p I^+(\eta)$ which contain $\eta$ coincide. Their common value $S$ is a closed, achronal, totally geodesic null hypersurface, and every point of $S$ belongs to an affinely complete lightlike line contained in $S$. On~$S$
\[
\theta=\sigma^2=\Ric(n)=0,\qquad b=\bar R=0 .
\]
The hypersurface $S$ is as regular as the Legendre map: it is $C^{k,\alpha}$ if $\ell\in C^{k,\alpha}$, $3\le k<\infty$, $0\le\alpha\le1$, and it is smooth (analytic) if so is $\LL$.
\end{theorem}

\begin{remark}[Relation with Galloway's theorems] \label{gal}
In Galloway's maximum principle \cite[Thm.\ III.4]{galloway00} the inequalities on the expansions are imposed in the sense of support hypersurfaces, and the null second fundamental forms of the hypersurfaces which support $S_1$ are assumed to be locally bounded from below. In Theorem \ref{max} the inequalities are required just almost everywhere, as in the Lorentzian version \cite[Thm.\ 5.4]{minguzzi26bartnik}. By Proposition \ref{supp} below, if they hold in the sense of support hypersurfaces then they hold almost everywhere, and no bound on the null second fundamental forms is needed. Hence in the Lorentzian case Theorem \ref{max} implies Galloway's maximum principle, and Theorem \ref{split} implies his null splitting theorem \cite[Thm.\ IV.1]{galloway00}.
\end{remark}

No causality condition is assumed in Theorem \ref{split}. The weighted versions of these results are Theorems \ref{wmax} and \ref{wsplit}. In fact the two cases are treated together, the unweighted one being recovered for $\psi=0$. The way in which $S$ splits is described in Section \ref{struct}, and the weighted case $N=1$, in which $S$ is just totally umbilic, is studied in Section \ref{umb}. 

In Section \ref{abso} we show that, if $\LL$ and $\psi$ are smooth, the weight can be absorbed into a modification of the Lagrangian which preserves the future causal cones and transforms $\Ric_1$ into the unweighted Ricci scalar (Proposition \ref{confm}). This holds also for weights which depend on the direction, and it does not involve any curvature or completeness assumption. So in the smooth case the weighted maximum principle and, for $\epsilon=0$, the weighted splitting theorem follow from Theorems \ref{max} and \ref{split} applied to the modified Lagrangian. The direct proof which we give first requires less regularity and covers the whole range of $\epsilon$.

The main point of the proof is the following. Let $S_1,S_2$ be the graphs of $h_1\le h_2$. The covectors $(-1,\xi_a)$ with spatial part $\xi_a=\nabla h_a$ are null, that is, $\xi_a$ belongs to the boundary $\Sigma_{(x,h_a)}$ of a strictly convex body $E_{(x,h_a)}$, and the expansions are, up to positive factors, the absolutely continuous parts of $\p_i[\Phi^i(x,h_a,\nabla h_a)]$ for a flux $\Phi$ which is determined by the Legendre map and by the (weighted) volume density. In the Lorentzian case $\Phi$ is affine in $\xi$, if there is no weight or if the weight is a function on $M$, and the difference of the two equations is immediately linear and elliptic. In general $\Phi$ is non-linear and $\p\Phi/\p\xi$ is neither symmetric nor positive. However, $\Phi$ is a positive multiple of the outer normal to $\Sigma$, hence it is strongly monotone {\em on pairs of points of} $\Sigma$, and this is sufficient (Lemma \ref{mono} and Lemma \ref{mat}). As the positive factor plays no role, direction-dependent weights can be included from the beginning.

\section{Preliminaries} \label{pre}

\subsection{Cylinders and null conormals}

Let $V$ be a smooth future-directed timelike field. As in \cite{minguzzi14d,reghyp} every point has a {\em cylinder} neighborhood $C\simeq(-\epsilon,\epsilon)\times B$, with $B$ an open ball of $\R^n$ and coordinates $(x^0,x)$, $V=\p_0$, in which a given locally achronal topological hypersurface through the point is a graph $x^0=h(x)$ of a Lipschitz function $h\colon B\to\R$. Let $\HH(x,p)=\LL(x,\ell^{-1}(p))$ be the co-Lagrangian and
\[
\hH(x,z,\xi):=\HH((z,x),(-1,\xi)),\qquad \HH^i:=\frac{\p\HH}{\p p_i}((z,x),(-1,\xi))=\frac{\p\hH}{\p \xi_i}.
\]
Let $E_{(x,z)}\subset\R^n$ be the set of $\xi$ such that $(-1,\xi)$ is the Legendre image of a future-directed causal vector at $(z,x)$, and let $\Sigma_{(x,z)}=\p E_{(x,z)}$. By \cite[Lemma 6.3]{reghyp}, $E_{(x,z)}$ is a compact strictly convex set with interior points, $\hH<0$ in its interior, $\hH=0$ and $\p_\xi\hH\ne0$ on $\Sigma_{(x,z)}$, and
\begin{equation} \label{tpos}
\zeta\in\R^n\backslash0,\quad \zeta_i\HH^i=0 \ \Rightarrow\ \frac{\p^2\hH}{\p\xi_i\p\xi_j}\zeta_i\zeta_j>0\qquad \textrm{on } \Sigma_{(x,z)}.
\end{equation}
Thus $\p_\xi\hH$ is an outer normal to $E_{(x,z)}$ on $\Sigma_{(x,z)}$.

If $\ell\in C^{2,1}$ and $H$ is a $C^0$ future null hypersurface, then its graphing function is locally semi-convex \cite[Prop.\ 6.1]{reghyp} (see \cite[Thm.\ 2.2]{chrusciel01} for the Lorentzian case). At its differentiability points, hence almost everywhere, $P=-\dd x^0+\dd h$ is a null covector \cite[Lemma 6.2]{reghyp}, namely
\begin{equation} \label{eik}
\nabla h(x)\in\Sigma_{(x,h(x))},\qquad \hH(x,h(x),\nabla h(x))=0,
\end{equation}
and for any future-directed lightlike tangent vector $n$ the number $a:=-g_n(n,V)$ is positive and
\begin{equation} \label{nn}
\ell(n)=aP,\qquad \tilde n^i=a\,\HH^i(x,h,\nabla h),
\end{equation}
where $\tilde n$ is the projection of $n$ to $B$.

\subsection{Weights}

Let $\psi$ be a function on the bundle of future-directed causal vectors, positively homogeneous of degree zero. It is understood as a $C^1$ function up to the light cone (that is, with a $C^1$ extension to a neighborhood, on which nothing depends). For a causal geodesic $\eta$ let $\psi_\eta(t)=\psi(\dot\eta(t))$. For $\psi\in C^2$ and $N\in\R\backslash\{n\}$ let \cite{lu19} (see \cite{ohta21} for the positive definite case)
\[
\Ric_N(v)=\Ric(v)+\psi_\eta''(0)-\frac{\psi_\eta'(0)^2}{N-n},\qquad \dot\eta(0)=v,
\]
$\Ric_\infty(v)=\Ric(v)+\psi_\eta''(0)$, while $\Ric_n(v)=\Ric(v)+\psi''_\eta(0)$ if $\psi'_\eta(0)=0$ and $\Ric_n(v)=-\infty$ otherwise. The {\em null $N$-convergence condition} is $\Ric_N(v)\ge0$ for every future-directed lightlike $v$. An affinely parametrized lightlike geodesic $\eta$ is future (past) $\epsilon$-complete if $\tau_\epsilon=\int^t e^{\frac{2(\epsilon-1)}{n-1}\psi_\eta(s)}\dd s$ diverges to $+\infty$ ($-\infty$) in the future (past) direction. We consider the range \cite[Prop.\ 6.3]{lu19}
\begin{equation} \label{range}
\epsilon=0 \textrm{ if } N=1,\qquad |\epsilon|<\sqrt{\tfrac{N-1}{N-n}}\ \textrm{ if } N\in(-\infty,1)\cup[n,+\infty],
\end{equation}
where the square root is $+\infty$ for $N=n$ and $1$ for $N=+\infty$. Usual affine completeness is $\epsilon=1$, and it is allowed for $N\in[n,+\infty)$. For $\psi=0$ all these conditions reduce to the null convergence condition and to affine completeness.

\subsection{The expansion} \label{exps}

Let
\begin{equation} \label{flux}
\begin{split}
\varrho(x,z,\xi)&:=e^{-\psi(w)}\sqrt{-\det g_w},\quad w=\ell^{-1}(-1,\xi)\in T_{(z,x)}M,\\
\Phi^i&:=\varrho\,\HH^i .
\end{split}
\end{equation}
For $\ell\in C^2$, $\psi\in C^1$, the function $\varrho$ is positive and $C^1$ in a neighborhood of $\cup\,\{(x,z)\}\times\Sigma_{(x,z)}$, and so is $\Phi$. We extend $\Phi$ outside a smaller neighborhood to a $C^1$ function, in an arbitrary way. For a $C^2$ null hypersurface graph of $h$ the weighted expansion $\theta_\psi:=\theta-\p_n(\psi(n))$ is given by \cite[Thm.\ 7.2, Sect.\ 12.1]{reghyp}
\begin{equation} \label{the}
\frac{\varrho}{a}\,\theta_\psi=\p_i\big[\Phi^i(x,h,\nabla h)\big]=\frac{\p\Phi^i}{\p\xi_j}\p_i\p_jh+\frac{\p\Phi^i}{\p z}\p_ih+\frac{\p\Phi^i}{\p x^i},
\end{equation}
and $\theta_\psi=\theta$ for $\psi=0$.

The algebraic properties of the flux need only $\ell\in C^2$. In all statements on $C^0$ null hypersurfaces we assume $\ell\in C^{2,1}$. Let $h$ be the graphing function of a $C^0$ future null hypersurface. Since $h$ is locally semi-convex, $\nabla h\in BV_{loc}\cap L^\infty_{loc}$. We write $[\p_i\p_jh]=(D^2h)_{ij}\,\leb+\mu^s_{ij}$, where $D^2h$ is the Alexandrov Hessian \cite[Sect.\ 6.4]{evans15} and $\mu^s=\mu^c+\mu^j$ is the singular part (Cantor and jump), which is positive semi-definite. Let
\[
v^i:=\Phi^i(x,h,\nabla h)\in BV_{loc}\cap L^\infty_{loc}.
\]
The expansion $\theta_\psi$ is defined almost everywhere by the absolutely continuous part of $[\p_iv^i]$,
\begin{equation} \label{dec}
[\p_iv^i]=\frac{\varrho}{a}\,\theta_\psi\,\leb+\Theta^s .
\end{equation}
By the chain rule in $BV$ \cite[Thm.\ 3.96]{ambrosio00}, almost everywhere $\frac{\varrho}{a}\theta_\psi$ is the last member of (\ref{the}) with $\p_i\p_jh$ replaced by $D^2h$. The definition is independent of $V$ and of the cylinder \cite[Prop.\ 7.5]{reghyp}. As $h$ is Lipschitz, ``almost everywhere'' can be understood equivalently with respect to $\leb$ on $B$ or to the $n$-dimensional Hausdorff measure of an auxiliary Riemannian metric on the hypersurface.

\begin{lemma} \label{sgn}
For a $C^0$ future null hypersurface $\Theta^s\ge0$. For a $C^0$ past null hypersurface the graphing function is locally semi-concave, {\em (\ref{eik})--(\ref{nn})} and {\em (\ref{dec})} hold, and $\Theta^s\le0$.
\end{lemma}

\begin{proof}
The first statement is \cite[Prop.\ 12.1]{reghyp}. We give the argument in a way that applies to the second one as well. The Cantor part of $[\p_i\p_jh]$ is $\pm\eta_i\eta_j|\mu^c|$, with $+$ in the semi-convex and $-$ in the semi-concave case, by Alberti's rank-one theorem \cite{alberti93} and symmetry. The function $\hH(x,h,\nabla h)$ vanishes almost everywhere, so its Cantor derivative vanishes, which gives $\eta_j\HH^j=0$ $|\mu^c|$-almost everywhere. Hence the density of $\Theta^c$ is
\[
\pm\frac{\p\Phi^i}{\p\xi_j}\eta_i\eta_j=\pm\Big(\varrho\,\frac{\p^2\hH}{\p\xi_i\p\xi_j}\eta_i\eta_j+(\eta\cdot\p_\xi\hH)(\eta\cdot\p_\xi\varrho)\Big)=\pm\varrho\,\frac{\p^2\hH}{\p\xi_i\p\xi_j}\eta_i\eta_j,
\]
which has the sign $\pm$ by (\ref{tpos}). On the jump set with normal $\nu$ the one-sided traces satisfy $\xi^\pm\in\Sigma_{(x,h(x))}$ and $\xi^+-\xi^-=\pm|\xi^+-\xi^-|\nu$, and the density of $\Theta^j$ with respect to the Hausdorff measure is
\[
(\Phi(\xi^+)-\Phi(\xi^-))\cdot\nu=\pm\frac{(\Phi(\xi^+)-\Phi(\xi^-))\cdot(\xi^+-\xi^-)}{|\xi^+-\xi^-|},
\]
which has the sign $\pm$ by Lemma \ref{mono}(a) below.

As for $C^0$ past null hypersurfaces, consider the reversed spacetime $(M,\LL^-)$, $\LL^-(v)=\LL(-v)$, whose future cone is the opposite of the original one, with weight $\psi^-(v)=\psi(-v)$. Its geodesics are those of $\LL$ traversed in the opposite direction, $\ell^-(v)=-\ell(-v)$, $D^-_X(-n)=-D_Xn$ and, if $\psi\in C^2$, $\Ric^-_N(-v)=\Ric_N(v)$. A $C^0$ past null hypersurface $H$ is a $C^0$ future null hypersurface of $(M,\LL^-)$. In the coordinates $(-x^0,x)$ its graphing function is $-h$, hence $h$ is semi-concave. The conormal $\dd(-h)-\dd(-x^0)=-P$ is a null covector of $\LL^-$, which gives (\ref{eik})--(\ref{nn}). The flux of $-h$ is $-v$ and the expansion with respect to $-n$ is $-\theta_\psi$, so that (\ref{dec}) for $\LL^-$ is the opposite of (\ref{dec}) for $\LL$.
\end{proof}

\section{The null maximum principle}

In this section we prove the null maximum principle, directly in the weighted case. Near the contact point the two hypersurfaces are the graphs of two functions $h_1\le h_2$ over the same ball, and we have to show that $h_1=h_2$. By (\ref{dec}) their expansions are determined by the divergence of the vector fields $\Phi^i(x,h_a,\nabla h_a)$, $a=1,2$. We show first that, although $\Phi$ is non-linear, the difference of these fields is linear in $u=h_2-h_1$ and in its gradient, with uniformly elliptic coefficients (Proposition \ref{lin}). Next we study the regularity of the hypersurfaces with vanishing expansion (Proposition \ref{reg}). In Section \ref{smax} we apply the strong maximum principle to $u$ and we prove the theorem. Finally, in Section \ref{ssup} we compare our assumptions on the expansions with those formulated through support hypersurfaces.

\subsection{Ellipticity on pairs of null conormals}

We start with the monotonicity of the flux (\ref{flux}) on the sets $\Sigma_{(x,z)}$ of the null conormals.

\begin{lemma} \label{mono}
Let $\ell\in C^2$, $\psi\in C^1$, and let $K=\overline{B'}\times[z_0,z_1]$, $B'\Subset B$, be a compact set of pairs $(x,z)$ in the cylinder. There are constants $c,L>0$ such that, for $(x,z),(x,z')\in K$:
\begin{itemize}
\item[(a)] for all $\xi,\zeta\in\Sigma_{(x,z)}$
\begin{align*}
(\Phi(x,z,\xi)-\Phi(x,z,\zeta))\cdot(\xi-\zeta)&\ge c|\xi-\zeta|^2,\\
|\Phi(x,z,\xi)-\Phi(x,z,\zeta)|&\le L|\xi-\zeta|;
\end{align*}
\item[(b)] there is a homeomorphism $T_{z,z'}\colon\Sigma_{(x,z)}\to\Sigma_{(x,z')}$, continuous in all its arguments, such that $T_{z,z}=\Id$ and
\[
|T_{z,z'}(\xi)-\xi|\le L|z-z'|,\qquad |\Phi(x,z',T_{z,z'}(\xi))-\Phi(x,z,\xi)|\le L|z-z'| .
\]
\end{itemize}
\end{lemma}

\begin{proof}
(a) For $\xi,\zeta\in\Sigma_{(x,z)}$ let $G(\xi,\zeta):=\p_\xi\hH(\xi)\cdot(\xi-\zeta)$. Since $\p_\xi\hH(\xi)$ is an outer normal to the convex set $E_{(x,z)}$ at $\xi$, we have $G\ge0$, and by strict convexity $G=0$ only for $\xi=\zeta$. We claim that $G(\xi,\zeta)\ge c_0|\xi-\zeta|^2$ with $c_0>0$ uniform on $K$. If not, there are $(x_k,z_k)\in K$ and $\xi_k\neq\zeta_k$ in $\Sigma_{(x_k,z_k)}$ with $\limsup G(\xi_k,\zeta_k)/|\xi_k-\zeta_k|^2\le0$. We can assume that $(x_k,z_k,\xi_k,\zeta_k)$ converge. The limits of $\xi_k$ and $\zeta_k$ must coincide, otherwise the limit of $G$ would be positive. Let $\Delta_k=\xi_k-\zeta_k$ and assume that $\Delta_k/|\Delta_k|\to e$. By Taylor's formula and $\hH(\xi_k)=\hH(\zeta_k)=0$,
\[
G(\xi_k,\zeta_k)=\tfrac12\,\p^2_\xi\hH(\xi'_k)(\Delta_k,\Delta_k),
\]
with $\xi_k'$ in the segment joining $\xi_k$ and $\zeta_k$. Dividing by $|\Delta_k|$ we get $\p_\xi\hH\cdot e=0$ at the limit point, and dividing by $|\Delta_k|^2$ we get the limit $\frac12\p_\xi^2\hH(e,e)$, which is positive by (\ref{tpos}), a contradiction. Now
\[
(\Phi(\xi)-\Phi(\zeta))\cdot(\xi-\zeta)=\varrho(\xi)G(\xi,\zeta)+\varrho(\zeta)G(\zeta,\xi)\ge2c_0\,(\min\varrho)\,|\xi-\zeta|^2 .
\]
The second inequality holds because $\Phi$ is $C^1$ and the sets $\Sigma_{(x,z)}$, $(x,z)\in K$, are uniformly bounded.

(b) Let $\xi_0(x,z)$ be the spatial part of the timelike covector $\ell(V)/[-\ell(V)(V)]$, whose zeroth component is $-1$. It is an interior point of $E_{(x,z)}$ and a $C^2$ function of $(x,z)$. By strict convexity $\Sigma_{(x,z)}=\{\xi_0(x,z)+r(x,z,\omega)\omega\colon |\omega|=1\}$, where $\omega\cdot\p_\xi\hH>0$ on $\Sigma_{(x,z)}$, so $r>0$ is $C^1$ by the implicit function theorem. We set $T_{z,z'}(\xi_0(x,z)+r(x,z,\omega)\omega)=\xi_0(x,z')+r(x,z',\omega)\omega$. The inequalities follow, as $\xi_0,r$ and $\Phi$ are $C^1$.
\end{proof}

The positivity in (a) comes from the convexity of $\Sigma$, and holds for any positive factor $\varrho$. This is why the weight, or the non-trivial dependence of $\sqrt{-\det g_w}$ on $\xi$, plays no role.

\begin{lemma} \label{mat}
Let $D,W\in\R^n$, $D\ne0$, satisfy $W\cdot D\ge c|D|^2$ and $|W|\le L|D|$. The symmetric matrix
\[
\bm{a}(W,D):=\frac{W\otimes W}{W\cdot D}+\Id-\frac{D\otimes D}{|D|^2}
\]
satisfies $\bm{a}D=W$ and $\lambda\,\Id\le\bm{a}\le\lambda^{-1}\Id$ with $\lambda=\lambda(c,L)>0$.
\end{lemma}

\begin{proof}
The first claim is clear, and $\bm{a}\le(1+L^2/c)\Id$. Let $u$ be a unit vector, $u=\alpha D/|D|+\beta e$ with $e\perp D$, $|e|=1$, and let $r=W\cdot D/|D|^2\in[c,L]$, $s=W\cdot e/|D|\in[-L,L]$. Then $\bm{a}(u,u)=(\alpha r+\beta s)^2/r+\beta^2$. This quadratic form in $(\alpha,\beta)$ has determinant $r\ge c$ and trace $r+s^2/r+1\le L+L^2/c+1$, so it is bounded from below by $c/(L+L^2/c+1)$.
\end{proof}

\begin{proposition} \label{lin}
Let $h_1,h_2\colon B\to\R$ be Lipschitz functions whose graphs lie in the cylinder and which satisfy {\em (\ref{eik})} almost everywhere. Let $u=h_2-h_1$ and $v_a^i=\Phi^i(x,h_a,\nabla h_a)$. On every ball $B'\Subset B$ there are bounded measurable functions $a^{ij}=a^{ji}$ and $b^i$, with $a^{ij}$ uniformly elliptic, such that almost everywhere
\begin{equation} \label{diff}
v_2^i-v_1^i=a^{ij}\p_ju+b^iu .
\end{equation}
\end{proposition}

\begin{proof}
Let $\xi_a=\nabla h_a(x)$, $\xi_1'=T_{h_1(x),h_2(x)}(\xi_1)\in\Sigma_{(x,h_2(x))}$, $D=\xi_2-\xi'_1$ and $W=\Phi(x,h_2,\xi_2)-\Phi(x,h_2,\xi_1')$. By Lemma \ref{mono}(a) and Lemma \ref{mat}, $W=\bm{a}D$, where $\bm{a}=\bm{a}(W,D)$ for $D\neq0$ and $\bm{a}=\Id$ for $D=0$. Since $D=\nabla u-(\xi_1'-\xi_1)$,
\[
v_2-v_1=\bm{a}\nabla u-\bm{a}(\xi_1'-\xi_1)+\big[\Phi(x,h_2,\xi_1')-\Phi(x,h_1,\xi_1)\big].
\]
By Lemma \ref{mono}(b) the last two terms are bounded in norm by a constant times $|u|$. So we define $b$ as their sum divided by $u$ where $u\ne0$, and $b=0$ where $u=0$ (there $\xi'_1=\xi_1$ and the two terms vanish). Measurability is clear, as all functions involved are Borel functions of $(x,h_a,\nabla h_a)$.
\end{proof}

\subsection{Regularity}

The next result is the weighted version of the last steps in the proof of \cite[Thm.\ 10.2]{reghyp}. We include the short proof for completeness.

\begin{proposition} \label{reg}
Let $\ell\in C^{k,\alpha}$, $\psi\in C^{k-1,\alpha}$, $2\le k<\infty$, $0<\alpha<1$. Let $h\in C^{1,1}_{loc}(B)$ satisfy {\em (\ref{eik})} and $\p_i[\Phi^i(x,h,\nabla h)]=0$ almost everywhere. Then $h\in C^{k,\alpha}_{loc}$. If $\LL$ and $\psi$ are smooth then $h$ is smooth. If $\LL$, $\psi$, $V$ and the coordinates of the cylinder are analytic then $h$ is analytic.
\end{proposition}

\begin{proof}
Let $w=\p_lh$, $l=1,\dots,n$, a locally Lipschitz function. As $v=\Phi(x,h,\nabla h)$ is locally Lipschitz, we can differentiate $\p_iv^i=0$ in the sense of distributions, and we can differentiate (\ref{eik}) almost everywhere,
\[
\p_i\Big(\frac{\p\Phi^i}{\p\xi_j}\p_jw+\frac{\p\Phi^i}{\p x^l}+\frac{\p\Phi^i}{\p z}w\Big)=0,\qquad \HH^j\p_jw+\frac{\p\hH}{\p x^l}+\frac{\p\hH}{\p z}w=0 .
\]
Multiplying the second equation by $\lambda\varrho^2\HH^i$, $\lambda>0$, and adding the result inside the divergence, we get
\[
\p_i(a^{ij}\p_jw+b^i)=0,\qquad a^{ij}=\frac{\p\Phi^i}{\p\xi_j}+\lambda\varrho^2\HH^i\HH^j,
\]
where $a^{ij}$ and $b^i$ are $C^{k-2,\alpha}$ functions of $(x,h,\nabla h)$. For $\zeta\in\R^n$
\[
a^{ij}\zeta_i\zeta_j=\varrho\,\p^2_\xi\hH(\zeta,\zeta)+(\zeta\cdot\p_\xi\hH)(\zeta\cdot\p_\xi\varrho)+\lambda\varrho^2(\zeta\cdot\p_\xi\hH)^2\ge c|\zeta|^2
\]
locally, for sufficiently large $\lambda$, by (\ref{tpos}) and compactness. Since $\nabla h$ is Lipschitz, $a^{ij},b^i\in C^{0,\alpha}$, thus $w\in C^{1,\alpha}$ by Schauder theory for equations in divergence form \cite[Sect.\ 8.11]{gilbarg01}, that is, $h\in C^{2,\alpha}$. If $h\in C^{r,\alpha}$ with $2\le r<k$, then $r-1\le k-2$ and so $a^{ij},b^i\in C^{r-1,\alpha}$. The same theory gives $w\in C^{r,\alpha}$, that is, $h\in C^{r+1,\alpha}$. By iterating we get $h\in C^{k,\alpha}$. The smooth case follows. In the analytic case, $h$ solves the quasi-linear equation obtained by expanding $\p_i\Phi^i=0$ and adding $\lambda\varrho^2\HH^i\p_i[\hH(x,h,\nabla h)]=0$. Its coefficients are analytic and it is elliptic at $h$, so $h$ is analytic by Morrey's theorem \cite{morrey58}.
\end{proof}

\subsection{The maximum principle} \label{smax}

We state the result in the weighted case. Theorem \ref{max} is obtained for $\psi=0$.

\begin{theorem} \label{wmax}
Let $\ell\in C^{2,1}$ and $\psi\in C^{1}$. Let $S_1$ be a $C^0$ future null hypersurface and $S_2$ a $C^0$ past null hypersurface which satisfy {\em (i)} of Theorem \ref{max} and
\[
\theta_{\psi,1}\ge0\ \textrm{ a.e.\ on } S_1,\qquad \theta_{\psi,2}\le0\ \textrm{ a.e.\ on } S_2 .
\]
Then $S_1$ and $S_2$ coincide in a neighborhood of $p$ and there they are a $C^{1,1}$ null hypersurface with $\theta_\psi=0$ almost everywhere. This hypersurface is $C^{k,\alpha}$ if $\ell\in C^{k,\alpha}$, $\psi\in C^{k-1,\alpha}$, $2\le k<\infty$, $0<\alpha<1$, and it is smooth (analytic) if so are $\LL$ and $\psi$.

Moreover, let $\ell\in C^3$, $\psi\in C^2$, and suppose that the null $N$-convergence condition holds. If $N\in(-\infty,1)\cup[n,+\infty]$, the hypersurface is totally geodesic, $\psi(n)$ is constant along its generators, and $\sigma^2=\Ric(n)=\bar R=0$. In this case the regularity of the hypersurface does not depend on that of $\psi$: it is $C^{k,\alpha}$ if $\ell\in C^{k,\alpha}$, $3\le k<\infty$, $0\le\alpha\le1$, and it is smooth (analytic) if so is $\LL$. If $N=1$, the hypersurface is totally umbilic, $b=\frac{\p_n\psi(n)}{n-1}\,\Id$, $\Ric_1(n)=0$ and $\bar R$ is proportional to the identity.
\end{theorem}

\begin{proof}
{\em Step 1: graphs.} In a sufficiently small cylinder around $p$ the hypersurfaces $S_1$ and $S_2$ are the graphs of a semi-convex function $h_1$ and of a semi-concave function $h_2$ over the same ball $B$, and $h_1(\bar x)=h_2(\bar x)$ at the center $\bar x$. Moreover, $h_1\le h_2$. Indeed, suppose $h_2(x)<h_1(x)$ and let $q=(h_2(x),x)$, $r=(h_1(x),x)$, so that $q\ll r$. By (i) there is $s\in S_1$ with $s\le q$, hence $s\ll r$, in contradiction with the achronality of $S_1$ in $O'$.

{\em Step 2: differential inequality.} By (\ref{dec}), Lemma \ref{sgn} and the assumption on the expansions, $[\p_iv^i_1]\ge0$ and $[\p_iv_2^i]\le0$ as measures on $B$. Let $B'\Subset B$ be a ball centered at $\bar x$. By Proposition \ref{lin} the non-negative Lipschitz function $u=h_2-h_1$ satisfies on $B'$
\begin{equation} \label{sup}
\p_i(a^{ij}\p_ju+b^iu)=[\p_iv_2^i]-[\p_iv_1^i]\le0
\end{equation}
in the sense of distributions, hence also when tested with non-negative functions in $W^{1,2}_0(B')$, by density and by the continuity of the left-hand side. That is, $u$ is a weak supersolution of a linear, uniformly elliptic equation in divergence form with bounded coefficients.

{\em Step 3: strong maximum principle.} Let $n\ge3$. By the weak Harnack inequality \cite[Thm.\ 8.18]{gilbarg01}, for $1\le q<n/(n-2)$ and every ball $B_{4R}(y)\subset B'$,
\[
R^{-n/q}\|u\|_{L^q(B_{2R}(y))}\le C\inf_{B_R(y)}u .
\]
No sign condition on $b^i$ is needed there. If $u(y)=0$ then $u=0$ in $B_{2R}(y)$. So the zero set of $u$ is open in the connected set $B'$. It is closed and contains $\bar x$, so $u=0$ in $B'$. If $n=2$ we apply the inequality in one more dimension, extending $u$ and $b$ trivially and $a$ with an identity block, which preserves (\ref{sup}). As $B'\Subset B$ is arbitrary, $h_1=h_2=:h$ on $B$.

{\em Step 4: regularity.} The function $h$ is locally both semi-convex and semi-concave, hence $C^{1,1}_{loc}$ \cite[Cor.\ 3.3.8]{cannarsa04}. In particular $\Theta^s=0$ and $0\le\theta_{\psi}\le0$ almost everywhere, so that $\p_iv^i=0$. The regularity claims in the first part of the theorem are those of Proposition \ref{reg}, where in the analytic case we choose an analytic cylinder.

{\em Step 5: totally geodesic property.} Let $\ell\in C^3$, $\psi\in C^2$. By the previous step the hypersurface is $C^{2}$, so $\theta_\psi=0$ everywhere. The Raychaudhuri equation holds along the generators of a $C^2$ null hypersurface \cite[Thm.\ 9.3]{reghyp} (indeed, $b=J'J^{-1}$ where $J$ is the Jacobi matrix, in a parallel frame of the screen, of the variation through the generators which start from a transverse section, and $J''=-\bar RJ$ implies $b'=-\bar R-b^2$). Thus for an affinely parametrized generator $\gamma$, $n=\dot\gamma$,
\begin{equation} \label{ray}
\theta'=-\Ric(n)-\sigma^2-\tfrac{1}{n-1}\theta^2 .
\end{equation}
Since $\theta=\psi_\gamma'$, for $N\ne n$ (with $\frac{1}{N-n}:=0$ for $N=\infty$)
\begin{equation} \label{key}
0\le\Ric_N(n)=\Ric(n)+\psi_\gamma''-\frac{(\psi_\gamma')^2}{N-n}=-\sigma^2-\Big(\frac{1}{n-1}+\frac{1}{N-n}\Big)(\psi_\gamma')^2 .
\end{equation}
The coefficient in parentheses is $\frac{N-1}{(n-1)(N-n)}$ for finite $N$. It is positive for $N\in(-\infty,1)\cup(n,+\infty]$, so $\sigma^2=0$ and $\psi_\gamma'=0$. For $N=n$ the condition $\Ric_n\ge0$ forces $\psi_\gamma'=0$ all over $\gamma$, hence $\psi_\gamma''=0$, $\theta=0$ and $\Ric(n)=\Ric_n(n)\ge0$, so (\ref{ray}) gives $\sigma^2=\Ric(n)=0$. In all these cases $\theta=0$ and $\sigma=0$, that is, $b=0$. Then $\Ric(n)=0$ by (\ref{ray}), and $\bar R=0$ by the Riccati equation. For $N=1$ the coefficient vanishes and we get just $\sigma=0$ and $\Ric_1(n)=0$, that is, $b=\frac{\theta}{n-1}\Id$ with $\theta=\p_n\psi(n)$, and by the Riccati equation $\bar R$ is proportional to the identity.

{\em Step 6: regularity for $N\ne1$.} We already know that the hypersurface is $C^2$ and totally geodesic. By \cite[Prop.\ 10.5]{reghyp}, whose proof is local, it is $C^{k,\alpha}$ if $\ell\in C^{k,\alpha}$, $k\ge3$, $0\le\alpha\le1$, and smooth if $\LL$ is smooth. If $\LL$ is analytic, we apply Proposition \ref{reg} with zero weight in an analytic cylinder, which is possible because $\theta=0$.
\end{proof}

\begin{remark}[Alternative local argument]
The maximum principle needs (\ref{diff}) just near a contact point $x_0$ of $h_1\le h_2$, with $h_1$ semi-convex and $h_2$ semi-concave. In this case there is an alternative argument. The functions $h_1,h_2$ are differentiable at $x_0$ with the same gradient $\xi_0$, and by semicontinuity of the generalized gradients $\nabla h_a(x)$, where defined, is close to $\xi_0$ for $x$ close to $x_0$. The flux $\Psi:=\Phi+\lambda\,\hH\,\p_\xi\hH$ coincides with $\Phi$ on $\Sigma$, and by (\ref{tpos}) the symmetric part of $\p\Psi/\p\xi$ is positive definite at $(x_0,h_a(x_0),\xi_0)$ for large $\lambda>0$, hence near this point (cf.\ the proof of Proposition \ref{reg}). By integrating the derivatives of $\Psi$ along the segments which join $(h_1,\nabla h_1)(x)$ and $(h_2,\nabla h_2)(x)$ one obtains (\ref{diff}) near $x_0$, with $a^{ij}$ uniformly elliptic but in general not symmetric. Proposition \ref{lin} does not require any contact nor that the gradients be close to each other.
\end{remark}

\subsection{Inequalities in the sense of support hypersurfaces} \label{ssup}

Let $S_1$ be a $C^0$ future null hypersurface. As in \cite{galloway00} we say that $\theta_\psi\ge0$ on $S_1$ {\em in the sense of support hypersurfaces} if for every $p\in S_1$ and $\delta>0$ there is a $C^2$ null hypersurface $W$ passing through $p$, which lies to the past side of $S_1$ near $p$, and whose expansion at $p$ is $\ge-\delta$. Here the lightlike tangent vectors are normalized with $a=1$, that is, $g_n(n,V)=-1$. A different normalization, for instance with respect to an auxiliary Riemannian metric, gives the same notion, because the ratio of the two scales is locally bounded and bounded away from zero. For a $C^0$ past null hypersurface $S_2$ the condition $\theta_\psi\le0$ is defined dually: $W$ lies to the future side of $S_2$ near $p$, and its expansion at $p$ is $\le\delta$.

\begin{proposition} \label{supp}
Let $\ell\in C^{2,1}$, $\psi\in C^1$. If $\theta_\psi\ge0$ on the $C^0$ future null hypersurface $S_1$ in the sense of support hypersurfaces, then $\theta_\psi\ge0$ almost everywhere on $S_1$. If $\theta_\psi\le0$ on the $C^0$ past null hypersurface $S_2$ in the sense of support hypersurfaces, then $\theta_\psi\le0$ almost everywhere on $S_2$.
\end{proposition}

\begin{proof}
Let $h_1$ be the graphing function of $S_1$ in a cylinder. Let $x$ be a point at which $h_1$ has an Alexandrov Hessian $D^2h_1(x)$ and the eikonal equation (\ref{eik}) can be differentiated, as happens almost everywhere. For $\delta>0$ let $f$ be the graphing function, near $x$, of the support hypersurface $W$ through $(h_1(x),x)$. Since $f\le h_1$, with equality at $x$, we have $\nabla f=\nabla h_1$ at $x$, and the matrix $A=D^2h_1(x)-D^2f(x)$ is positive semi-definite. Moreover, $A_{ij}\HH^j=0$, as follows by differentiating (\ref{eik}) at $x$ for both functions. By (\ref{the}) and (\ref{flux}) the difference of the expansions of $S_1$ and $W$ at this point is
\[
\frac{1}{\varrho}\frac{\p\Phi^i}{\p\xi_j}A_{ij}=\frac{\p^2\hH}{\p\xi_i\p\xi_j}A_{ij}+\frac{1}{\varrho}\frac{\p\varrho}{\p\xi_j}\HH^iA_{ij}=\frac{\p^2\hH}{\p\xi_i\p\xi_j}A_{ij}\ge0 .
\]
The last inequality follows from (\ref{tpos}), because $A$ is a sum of terms $\zeta\otimes\zeta$ with $\zeta_i\HH^i=0$. So $\theta_{\psi}\ge-\delta$ at this point of $S_1$, and $\delta$ is arbitrary. The statement on $S_2$ is obtained by passing to the reversed spacetime, as in the proof of Lemma \ref{sgn}.
\end{proof}

In particular, Theorems \ref{max} and \ref{wmax} hold with the inequalities on the expansions understood in the sense of support hypersurfaces. For $\psi=0$ and $\LL$ the quadratic Lagrangian of a smooth Lorentzian metric, Theorem \ref{max} then gives Galloway's maximum principle \cite[Thm.\ III.4]{galloway00}, without the assumption that the null second fundamental forms of the support hypersurfaces be locally bounded from below.

\section{Sign of the expansion}

The hypotheses of the maximum principle follow from completeness. This is \cite[Thms.\ 9.1, 12.3]{reghyp}, whose proof we give in some detail since it is the point where completeness enters.

\begin{proposition} \label{pos}
Let $\ell\in C^3$, $\psi\in C^2$. Suppose that the null $N$-convergence condition holds, with $N\in(-\infty,1]\cup[n,+\infty]$. Let $H$ be an achronal $C^0$ future null hypersurface such that from every $p\in H$ there starts a future-inextendible lightlike geodesic contained in $H$, and suppose that these geodesics are future $\epsilon$-complete, with $\epsilon$ in the range {\em (\ref{range})}. Then $\theta_\psi\ge0$ almost everywhere on $H$. Dually, for achronal $C^0$ past null hypersurfaces with past $\epsilon$-complete past-inextendible generators, $\theta_\psi\le0$ almost everywhere.
\end{proposition}

\begin{proof}
The dual statement follows by considering $\LL^-$ and $\psi^-$ as in the proof of Lemma \ref{sgn}.

Let $h$ be a local graphing function. For almost every $x$ the following properties hold: $h$ has at $x$ a second-order Taylor polynomial $Q$ with Hessian $D^2h(x)$, (\ref{eik}) holds, $\frac{\varrho}{a}\theta_\psi$ is given by the last member of (\ref{the}) with $D^2h$ in place of the Hessian, and
\begin{equation} \label{eikd}
\HH^jD^2_{ij}h=-\frac{\p\hH}{\p x^i}-\frac{\p\hH}{\p z}\p_ih .
\end{equation}
The last equation is the absolutely continuous part of the derivative of $\hH(x,h,\nabla h)=0$. Let $x_*$ be such a point, $p=(h(x_*),x_*)$, and suppose $\theta_\psi(p)<0$. The tangent of the future generator $\gamma$ from $p$ is the unique future-directed lightlike vector (up to scale) determined by $\nabla h(x_*)$.

{\em Comparison surface.} Let $\tilde T\subset B$ be the intersection with $B$ of the hyperplane through $x_*$ orthogonal to $\p_\xi\hH(x_*,h(x_*),\nabla h(x_*))$ in $\R^n$. For $\delta>0$ let $S_\delta$ be the graph of $Q+\delta|x-x_*|^2$ over a small neighborhood of $x_*$ in $\tilde T$. If the neighborhood is small, points of $S_\delta$ do not lie below $H$, that is, for every $s\in S_\delta$ there is $q\in H$ with $q\le s$. The covector $P=-\dd x^0+\dd h$ at $p$ is null and annihilates $T_pS_\delta$. By the implicit function theorem there is a unique local branch through $P$ of null covectors on $S_\delta$, normalized by $p_0=-1$, which annihilate $TS_\delta$, and it is $C^3$. Let $m$ be the corresponding lightlike vector field on $S_\delta$. Since $\ell\in C^3$ the spray is $C^2$, and the geodesics with initial velocity $m$ generate near $p$ a $C^2$ null hypersurface $N_\delta$ \cite{minguzzi15}, which contains a segment of $\gamma$. Let $f$ be its graphing function. Then $f(x_*)=h(x_*)$, $\nabla f(x_*)=\nabla h(x_*)$, and (\ref{eikd}) holds also for $f$. Therefore $A=D^2f(x_*)-D^2h(x_*)$ satisfies $A_{ij}\HH^j=0$, and $A_{ij}\zeta^i\zeta^j=2\delta|\zeta|^2$ for $\zeta$ tangent to $\tilde T$. So $|A|\le C\delta$, and by (\ref{the}) the weighted expansion of $N_\delta$ at $p$ is negative for sufficiently small $\delta$. We fix such a $\delta$.

{\em Focusing.} Let $\gamma\colon[0,\bar t)\to M$ be affinely parametrized, $\gamma(0)=p$, $\dot\gamma(0)=m(p)$, and let $J(t)$, $J(0)=\Id$, be the Jacobi matrix, in a parallel frame of the screen, of the variation through the geodesics which start from $S_\delta$ with velocity $m$. The first zero of $\det J$, if any, is the first focal point of the congruence on $\gamma$. Suppose that there is none. Then the expansion $\theta(t)$ of the congruence is finite and satisfies (\ref{ray}) on $[0,\bar t)$. Let $\vartheta=\theta-\psi'_\gamma$, so that $\vartheta(0)<0$. For $N\neq n$ let $c_N=\frac{N-1}{N-n}$ ($c_N=1$ if $N=\infty$). From (\ref{ray}) and $\Ric_N\ge0$
\begin{align*}
\vartheta'&=-\Ric_N(\dot\gamma)-\sigma^2-\tfrac{1}{n-1}(\vartheta+\psi'_\gamma)^2-\tfrac{1}{N-n}(\psi'_\gamma)^2\\
&\le-\tfrac{1}{n-1}\big(\vartheta^2+2\vartheta\psi'_\gamma+c_N(\psi_\gamma')^2\big).
\end{align*}
For $\vartheta_\epsilon:=e^{\frac{2(1-\epsilon)}{n-1}\psi_\gamma}\vartheta$ and $\dd\tau_\epsilon=e^{\frac{2(\epsilon-1)}{n-1}\psi_\gamma}\dd t$ we get
\[
\frac{\dd\vartheta_\epsilon}{\dd\tau_\epsilon}\le-\frac{e^{\frac{4(1-\epsilon)}{n-1}\psi_\gamma}}{n-1}\big(\vartheta^2+2\epsilon\vartheta\psi_\gamma'+c_N(\psi_\gamma')^2\big)\le-\frac{1}{n-1}\Big(1-\frac{\epsilon^2}{c_N}\Big)\vartheta_\epsilon^2,
\]
where for $N=1$ (hence $c_N=\epsilon=0$) the last parenthesis is replaced by $1$. The same holds, with $1$ in place of the parenthesis, for $N=n$, since in this case $\psi_\gamma'=0$. The coefficient is negative by (\ref{range}), so $\vartheta_\epsilon\to-\infty$ before $\tau_\epsilon$ increases by $(n-1)\big[\big(1-\frac{\epsilon^2}{c_N}\big)|\vartheta_\epsilon(0)|\big]^{-1}$. This is a contradiction, as $\tau_\epsilon$ is unbounded and $\vartheta_\epsilon$ is finite on $[0,\bar t)$. Hence there is a first focal point $\gamma(t_f)$, $0<t_f<\bar t$.

{\em Conclusion.} Let $t'\in(0,t_f)$ be so small that $\gamma(t')$ has a compact neighborhood $U'$ such that every point of $N_\delta\cap U'$ belongs to a generator of $N_\delta$ and lies there to the future of $S_\delta$. The regular null hypersurface $N_\delta\cap U'$, with its generators, is a congruence whose Jacobi matrix, normalized at $\gamma(t')$, is $J(t)J(t')^{-1}$. So its first focal point on $\gamma$ is still $\gamma(t_f)$. As the spray is $C^2$, the congruence is $C^2$, which is what the argument of \cite[Prop.\ 5.1(a)]{minguzzi15} requires. According to it, for $t_f<t<\bar t$ there is a timelike curve from a point $s'\in N_\delta\cap U'$ to $\gamma(t)$. Then there are $s\in S_\delta$ and $q\in H$ with $q\le s\le s'\ll\gamma(t)$, thus $q\ll\gamma(t)$ with $q,\gamma(t)\in H$, in contradiction with the achronality of $H$.
\end{proof}

\section{The null splitting theorem}

We prove a slightly more general result which does not mention lines. A subset $P\subset M$ is a past set if $I^-(P)\subset P$, and a future set if $I^+(P)\subset P$.

\begin{theorem} \label{two}
Let $\ell\in C^3$, $\psi\in C^2$, and suppose that the null $N$-convergence condition holds, $N\in(-\infty,1]\cup[n,+\infty]$. Let $P$ be an open past set and $F$ an open future set, with $P\cap F=\emptyset$. Suppose that
\begin{itemize}
\item[(a)] from every $p\in\p P$ there starts a future-inextendible lightlike geodesic contained in $\p P$, and all such geodesics are future $\epsilon$-complete;
\item[(b)] at every $p\in\p F$ there ends a past-inextendible lightlike geodesic contained in $\p F$, and all such geodesics are past $\epsilon'$-complete,
\end{itemize}
with $\epsilon,\epsilon'$ in the range {\em (\ref{range})}. If a connected component $S_P$ of $\p P$ intersects a connected component $S_F$ of $\p F$, then $S_P=S_F=:S$. The set $S$ is a closed achronal null hypersurface with $\theta_\psi=0$, and every point of $S$ belongs to a lightlike line contained in $S$. If $N\ne1$ then $S$ is totally geodesic, $\psi(n)$ is constant along the generators, $\sigma^2=\Ric(n)=\bar R=0$, and all the generators of $S$ are affinely complete in both directions. If $N=1$ then $S$ is totally umbilic with $b=\frac{\p_n\psi(n)}{n-1}\Id$ and $\Ric_1(n)=0$. The regularity of $S$ is that of Theorem \ref{wmax}.
\end{theorem}

\begin{proof}
The boundaries $\p P$ and $\p F$ are closed achronal topological hypersurfaces; the usual proof \cite[Prop.\ 6.3.1]{hawking73} relies on causality theory only, which is the same as in the Lorentzian case \cite{minguzzi15,minguzzi17}. By (a) $\p P$ is a $C^0$ future null hypersurface and by (b) $\p F$ is a $C^0$ past null hypersurface. By Proposition \ref{pos}, $\theta_\psi\ge0$ a.e.\ on $\p P$ and $\theta_\psi\le0$ a.e.\ on $\p F$.

Let $z\in\p P\cap\p F$. In a small cylinder around $z$, with base $B$, we have $P=\{x^0<h_1(x)\}$ and $F=\{x^0>h_2(x)\}$ up to the graphs, that is, $\p P$ and $\p F$ are the graphs of $h_1$ and $h_2$. Since $P\cap F=\emptyset$ we have $h_1\le h_2$, with equality at the base point of $z$. By the proof of Theorem \ref{wmax} (from Step 2 on) $h_1=h_2$ on $B$ and the common graph has all the stated local properties.

Thus $\p P\cap\p F$ is open in $\p P$ and in $\p F$. It is also closed. Since $S_P$ is connected and intersects $\p F$, we have $S_P\subset\p F$. So $S_P$ is a connected subset of $\p F$ which intersects $S_F$, thus $S_P\subset S_F$. By symmetry $S_P=S_F$. A component of a closed set is closed, so $S$ is closed, and it is achronal as a subset of $\p P$. It is open in $\p P$, so it is a hypersurface.

Let $q\in S$, let $\gamma^+$ be the geodesic of (a) starting from $q$ and $\gamma^-$ that of (b) ending at $q$. They are connected, hence they are contained in $S$. Since $S$ is a $C^1$ null hypersurface, both are tangent at $q$ to the unique lightlike direction of $T_qS$. After a positive affine reparametrization of one of them their velocities at $q$ coincide, so $\gamma^-\cup\gamma^+$ is an inextendible lightlike geodesic. It is achronal because $S$ is. If $N\ne1$, then $\psi$ is constant on its velocity, thus $\tau_\epsilon$ and $\tau_{\epsilon'}$ are affine parameters on it, and it is affinely complete by (a) and (b).
\end{proof}

\begin{lemma} \label{line}
Let $\eta$ be a lightlike line. Then $P=I^-(\eta)$ and $F=I^+(\eta)$ are disjoint, $\eta\subset\p P\cap\p F$, from every $z\in\p P$ there starts a future-inextendible lightlike geodesic contained in $\p P$, and at every $z\in\p F$ there ends a past-inextendible lightlike geodesic contained in $\p F$.
\end{lemma}

\begin{proof}
If $y\in P\cap F$ then $\eta(s)\ll y\ll\eta(t)$ for some $s,t$, against the achronality of $\eta$. Clearly $\eta\subset\overline P$, and $\eta\cap P=\emptyset$ by achronality. As $P$ is open, $\eta\subset\p P$, and similarly for $F$.

Let $\eta$ be parametrized on $\R$ by the arc length of a complete auxiliary Riemannian metric (no affine completeness of $\eta$ is assumed). Let $z\in\p P$ and let $z_k\in P$, $z_k\to z$. There are timelike curves $\sigma_k$ from $z_k$ to some $\eta(t_k)$. Let $\gamma_k$ be the concatenation of $\sigma_k$ and $\eta|_{[t_k,+\infty)}$, a future-inextendible causal curve starting from $z_k$. It is contained in $P\cup\eta\subset\overline P$. By the limit curve theorem, in the version for curves with one endpoint \cite[Prop.\ 6.1, Prop.\ 6.5 and following comments]{minguzzi15} \cite{minguzzi17}, a subsequence converges, uniformly on compact subsets if parametrized with the arc length of the auxiliary metric, to a future-inextendible causal curve $\gamma$ starting from $z$ and contained in $\overline P$. If a point $y\in\gamma$ belonged to the open past set $P$, there would be $y'\in P$ with $y\ll y'$, hence $z\le y\ll y'$ would give $z\in P$, a contradiction. So $\gamma\subset\p P$, which is achronal. A causal curve contained in an achronal set is, up to parametrization, a lightlike geodesic. The other statement is dual.
\end{proof}

\begin{theorem}[Weighted null splitting theorem] \label{wsplit}
Let $\ell\in C^3$, $\psi\in C^2$, and suppose that the null $N$-convergence condition holds for some $N\in(-\infty,1]\cup[n,+\infty]$. Let $\eta$ be a lightlike line such that the future-inextendible lightlike geodesics contained in $\p I^-(\eta)$ are future $\epsilon$-complete, and the past-inextendible lightlike geodesics contained in $\p I^+(\eta)$ are past $\epsilon'$-complete, with $\epsilon,\epsilon'$ in the range {\em (\ref{range})}. Then the connected components of $\p I^-(\eta)$ and $\p I^+(\eta)$ which contain $\eta$ coincide, and their common value $S$ has all the properties listed in Theorem \ref{two}.
\end{theorem}

\begin{proof}
By Lemma \ref{line} we can apply Theorem \ref{two} with $P=I^-(\eta)$, $F=I^+(\eta)$ to the components which contain $\eta$.
\end{proof}

Theorem \ref{split} is the case $\psi=0$. For functions $\psi$ on $M$ and Lorentzian metrics, Theorem \ref{wsplit} is analogous to \cite[Thm.\ 1.6]{woolgar18} and \cite[Thm.\ 3.1]{ling25}. The synthetic dimension of \cite{woolgar18} is $N+1$ in our notation, and the parameter $m$ of \cite{ling25} is $N-n$. So our borderline case $N=1$ corresponds to the synthetic dimension $2$ in \cite{woolgar18} and to $m=1-n$ in \cite{ling25} (where it is written $m=2-n$, as there $n$ is the spacetime dimension), in which these authors also obtain a totally umbilic hypersurface. A similar loss of rigidity for $N=1$ occurs in the timelike case, where the splitting is only that of a warped product \cite{woolgar16}. In those works the completeness conditions are the usual one ($\epsilon=1$) for $N\in(n,+\infty)$ and that with $\epsilon=0$ in the other cases, which in \cite{woolgar18} is added to the usual one. Here $\epsilon$ and $\epsilon'$ can take any value in the range (\ref{range}), only the geodesics contained in the two boundaries are involved, and the value $N=n$ is included.

\subsection{Structure of the hypersurface} \label{struct}

In this subsection $\LL$ is smooth and $S$ is the hypersurface of Theorem \ref{split}. Let $\hat g=g_n|_{TS\times TS}$. It does not depend on the choice of the future-directed lightlike tangent field $n$, because $g_v$ is positively homogeneous of degree zero. It is degenerate, with kernel spanned by $n$.

\begin{proposition} \label{prod}
Under the assumptions of Theorem \ref{split}, let $\LL$ be smooth.
\begin{itemize}
\item[(i)] $\Lie_n\hat g=0$ for every lightlike tangent field $n$. Thus every point of $S$ has a neighborhood in $S$ diffeomorphic to $I\times Q$, $I$ an interval, $Q$ an $(n-1)$-dimensional manifold, where the first factor is tangent to the generators and $\hat g=0\oplus g_Q$ with $g_Q$ a Riemannian metric on $Q$.
\item[(ii)] If $(M,\LL)$ is globally hyperbolic then this splitting is global: $S\simeq\R\times Q$, $\hat g=0\oplus g_Q$, where $Q=S\cap\Sigma$, $\Sigma$ is any smooth spacelike Cauchy hypersurface \cite{minguzzi17}, $Q$ is connected and closed in $\Sigma$, and the curves $\R\times\{q\}$ are affinely parametrized complete lightlike lines. (We do not claim that $g_Q$ is complete, nor that the splitting extends to a neighborhood of $S$.)
\item[(iii)] Let $I_\alpha=\frac{\p}{\p v^\alpha}\ln\sqrt{-\det g_v}$ be the mean Cartan torsion, $J_\alpha$ the mean Landsberg tensor, $I_n$ and $J_n$ their values at the support vector $n$, and let $n$ be chosen geodesic ($D_nn=0$), locally in (i) and globally in (ii). In the splittings of (i) and (ii)
\[
\omega=\omega_Q+\tfrac12\,j,\qquad j:=J_n|_{TS}=(\tilde D_nI_n)|_{TS},\qquad j(n)=0,
\]
where $\omega_Q$ is the pullback of a 1-form on $Q$. The 1-form $j$ does not depend on the choice of the field $n$, while $\omega_Q\mapsto\omega_Q+\dd f$ under $n\mapsto e^fn$, where $f$ is constant along the generators. So $\dd\omega_Q$ is the pullback of a 2-form on $Q$ which depends just on $S$. Moreover, $\Ric_n|_{TS}=\frac12\Lie_nj$. If the equation $\chi_\alpha=0$ of \cite{minguzzi26d} holds, then $\Lie_nj=0$, so $\Ric_n|_{TS}=0$ and $\omega$ itself is the pullback of a 1-form on $Q$.
\end{itemize}
\end{proposition}

\begin{proof}
Claim (i) is one of the equivalent formulations of $b=0$ \cite[Prop.\ 4.1]{minguzzi26d}, together with $\hat g(n,\cdot)=0$, applied in a flow box of $n$.

(ii) Every lightlike line contained in $S$ is an inextendible causal curve, so it intersects $\Sigma$ exactly once. As $n$ is transverse to $\Sigma$, $Q$ is a smooth hypersurface of $S$, closed in $\Sigma$. The generators are future complete because the half-generators are contained in $\p I^-(\eta)$, and past complete because they are contained in $\p I^+(\eta)$. Let $n$ be a smooth future-directed lightlike field along $Q$ tangent to $S$, and let $F\colon\R\times Q\to S$ be the map $(t,q)\mapsto\gamma_q(t)$, where $\gamma_q$ is the geodesic with $\dot\gamma_q(0)=n(q)$. It is smooth, and it is a bijection since each generator intersects $Q$ exactly once. Its inverse is smooth, because the parameter at which a generator meets $\Sigma$ depends smoothly on the initial condition, by transversality. So $F$ is a diffeomorphism, and $F_*\p_t$ is a lightlike geodesic field on $S$ which extends $n$. The metric $\hat g$ is invariant under its flow and annihilates it, hence it is $0\oplus\hat g|_Q$. Since $S$ is connected, so is $Q$.

(iii) By \cite[Lemma 11.4, Thm.\ 11.5]{reghyp}, which are local and require only that $S$ is a smooth totally geodesic null hypersurface and that the null convergence condition holds, $j$ is well defined with $j(n)=0$, $\Ric_n|_{TS}=i_n\dd\omega=\frac12\Lie_nj$, and the 1-form $\tilde\omega=\omega-\frac12j$ satisfies $\tilde\omega(n)=\kappa$ and $i_n\dd\tilde\omega=0$. If $D_nn=0$ then $\kappa=0$, thus $\Lie_n\tilde\omega=i_n\dd\tilde\omega+\dd(\tilde\omega(n))=0$. As $\tilde\omega$ is also annihilated by $n$, it is the pullback of a 1-form on $Q$ (while $j$ and $\omega$ separately need not be such). A field $e^fn$ is geodesic iff $\p_nf=0$, and then $\tilde\omega\mapsto\tilde\omega+\dd f$, so $\dd\tilde\omega$ is unchanged. Finally, if $\chi_\alpha=0$ then $\Lie_nj=0$ by the same theorem, and $j(n)=0$, so $j$ is also a pullback from $Q$.
\end{proof}

Thus the condition $\chi_\alpha=0$ is not needed for the splitting of the rotation form, provided that $\omega$ is corrected with the 1-form $j$, which is a purely Finslerian term. In the Lorentzian case $j=0$. By Proposition \ref{prod}(i) the generators define a Riemannian flow on $S$. We refer to \cite{gutierrez25} for some consequences of this fact in Lorentzian geometry.

The proposition has the following weighted version. Let $S$ be the hypersurface of Theorem \ref{two}, with $\LL$ and $\psi$ smooth, and let $\check\LL$ be the Lagrangian of Proposition \ref{confm} below, which satisfies the null convergence condition. By that proposition $S$ is totally geodesic in $(M,\check\LL)$, and $\tau_0$ is an affine parameter there. The generators of $S$ are complete with respect to $\tau_0$: for $N=1$ we have $\epsilon=\epsilon'=0$, while for $N\ne1$ they are affinely complete in $(M,\LL)$ and $\psi$ is constant along each of them by Theorem \ref{two}. So all the claims of Proposition \ref{prod} hold for $S$ in $(M,\check\LL)$. If $N\ne1$ then (i) and (ii) hold in $(M,\LL)$ as well. The same is true of (iii), except possibly for the last sentence, with $I_\alpha$ and $J_\alpha$ replaced by the tensors of the weighted volume density $e^{-\psi}\sqrt{-\det g_v}$, that is, by $I^\psi_\alpha=I_\alpha-\frac{\p\psi}{\p v^\alpha}$ and by its derivative $J^\psi_\alpha$ along the geodesic spray. In fact, for $j^\psi:=J^\psi_n|_{TS}$ we have $\Ric_n|_{TS}=\frac12\Lie_nj^\psi$, and the 1-form $\omega-\frac12j^\psi$ has all the properties used in the proof \cite[Prop.\ 12.7]{reghyp}. By the same result this 1-form differs from that of $\check\LL$ by the differential of the function $\frac{1}{n-1}\psi(n)$, which is constant along the generators. So the 2-form $\dd\omega_Q$ is the same for $\LL$ and $\check\LL$. If $\psi$ is a function on $M$ then $j^\psi=j$.

By \cite[Thm.\ 4.12]{minguzzi26d}, the hypersurface $S$ of Theorem \ref{split} is totally geodesic also in the Lorentzian spacetime $(U,g_n)$, where $U$ is a neighborhood of $S$ and $n$ is extended arbitrarily, with the same $\omega$ and the same affine parameters. Hence, as far as the geometry of $S$ is concerned, the splitting is a Lorentzian one. The Finslerian aspects enter through the fact that $g_n$ is the metric at the support vector tangent to the generators of $S$. As in \cite{minguzzi26d}, we do not claim that geodesics which start tangent to $S$ in directions different from $n$ remain in $S$.

\subsection{The totally umbilic case $N=1$} \label{umb}

Let $\LL$ and $\psi$ be smooth, and let $S$ be the hypersurface of Theorem \ref{two} for $N=1$, so that $\epsilon=0$, $\theta=\p_n\psi(n)$ and $b=\frac{\p_n\psi(n)}{n-1}\Id$. We show first that this case can be reduced to the totally geodesic one in a Lorentzian neighborhood of $S$. Let $n$ be a future-directed lightlike tangent field on $S$, extended to a neighborhood $U$ of $S$ so that $g_n$ is a Lorentzian metric on $U$. The function $\psi(n)$ on $S$ does not depend on the choice of $n$, since $\psi$ is homogeneous of degree zero. Let $f\colon U\to\R$ be a smooth function such that
\[
f=-\tfrac{1}{n-1}\,\psi(n)\quad\textrm{on } S,\qquad \tilde g:=e^{2f}g_n .
\]

\begin{proposition} \label{umbp}
Under the previous assumptions
\begin{itemize}
\item[(i)] $S$ is totally umbilic in the Lorentzian spacetime $(U,g_n)$ and totally geodesic in the Lorentzian spacetime $(U,\tilde g)$. The parameter $\tau_0$ along the generators of $S$ is an affine parameter for $\tilde g$. Hence the generators of $S$ are complete in $(U,\tilde g)$.
\item[(ii)] Every point of $S$ has a neighborhood in $S$ diffeomorphic to $I\times Q$, with the first factor tangent to the generators, in which
\[
\hat g=0\oplus e^{\frac{2}{n-1}\psi(n)}g_Q ,
\]
with $g_Q$ a Riemannian metric on $Q$. If $(M,\LL)$ is globally hyperbolic then $S\simeq\R\times Q$ globally, with $Q$ as in Proposition \ref{prod}{\em (ii)}, where the curves $\R\times\{q\}$ are the generators parametrized by $\tau_0$.
\item[(iii)] Along an affinely parametrized generator $\gamma$ the positive function $\varphi=e^{\psi_\gamma/(n-1)}$ satisfies
\begin{equation} \label{phi}
\varphi''=-\tfrac{1}{n-1}\,\Ric(\dot\gamma)\,\varphi .
\end{equation}
Therefore, if $\Ric(\dot\gamma)\ge0$ and $\gamma$ is affinely complete, then $\psi_\gamma$ is constant and $b=0$ on $\gamma$. In particular, if $(M,\LL)$ satisfies also the (unweighted) null convergence condition and the generators of $S$ are affinely complete, then $S$ is totally geodesic.
\item[(iv)] There is no non-empty open subset of $S$ whose generators all pass through the same point of $M$. In this sense, $S$ is nowhere part of a null cone.
\end{itemize}
\end{proposition}

\begin{proof}
(i) The null Weingarten map, the surface gravity and the affine parameters of the generators are the same in $(M,\LL)$ and $(U,g_n)$ \cite[Prop.\ 7.1]{reghyp} \cite[Thm.\ 4.12]{minguzzi26d}, which gives the first claim. The invariance of total umbilicity under conformal changes is well known \cite[Lemma 5.1]{gutierrez15}. More precisely, for $X\in TS$ the formula for the conformal change of the Levi-Civita connection reads $\tilde\nabla_Xn=\nabla_Xn+X(f)n+n(f)X$, because $g_n(X,n)=0$. Thus $\tilde b=b+\p_nf\,\Id=0$. If $t$ is an affine parameter for $g_n$, then an affine parameter $\tilde t$ for $\tilde g$ along a lightlike geodesic is determined by $\dd\tilde t=e^{2f}\dd t=e^{-\frac{2}{n-1}\psi_\gamma}\dd t=\dd\tau_0$. By Theorem \ref{two} every generator is contained in $\p P\cap\p F$, so it is complete with respect to $\tau_0$ in both directions.

(ii) By (i) $\Lie_n(e^{2f}\hat g)=0$, and we argue as in the proof of Proposition \ref{prod} with $e^{2f}\hat g$ in place of $\hat g$ and $\tilde g$-geodesic $n$.

(iii) We have $\sigma=0$ and $\theta=\psi_\gamma'=(n-1)\varphi'/\varphi$, so (\ref{ray}) becomes (\ref{phi}). If $\Ric(\dot\gamma)\ge0$ then $\varphi$ is a positive concave function on $\R$, hence a constant.

(iv) The generators of $S$ are inextendible geodesics contained in $S$. If those of a non-empty open subset passed through $q\in M$, then $q\in S$ and they would all be tangent at $q$ to the only lightlike direction of $T_qS$. By uniqueness they would coincide, so the open subset would be contained in the image of a single geodesic, which has zero $n$-dimensional measure as $n\ge2$, a contradiction.
\end{proof}

Since $S$ is a closed embedded hypersurface, the function $f$ can be chosen defined all over $M$, and then $S$ is totally geodesic also for the Lagrangian $e^{2f}\LL$. However, $e^{2f}\LL$ need not satisfy the null convergence condition away from $S$. This is remedied by the anisotropic change studied in the next subsection.

\subsection{Absorption of the weight by an anisotropic conformal change} \label{abso}

In this subsection $\LL$ and $\psi$ are smooth. No assumption is made on the curvature or on the completeness of the geodesics. We recall that the lightlike geodesics, up to parametrization, depend only on the distribution of the light cones and not on the Lagrangian \cite[Prop.\ 12]{minguzzi17aff} \cite[Sect.\ 3.3]{minguzzi17grav}. In particular, they are the same for $\LL$ and $e^{\varphi}\LL$, with $\varphi$ homogeneous of degree zero. These Lagrangians are called anisotropically conformal. Their classes correspond bijectively to the cone structures \cite{javaloyes20}. See \cite{voicu18} for the case in which $\varphi$ does not depend on the direction, and \cite{javaloyes21} for the invariance of the lightlike geodesics and of their focal points in any signature. The behavior of the null flag curvature has been obtained in \cite{inagaki26}. We want to absorb the weight in this way. The difficulty is that the product of $\LL$ with a function which depends on the direction need not be a Finsler Lagrangian, see the example in Remark \ref{redr}.

\begin{proposition} \label{confm}
Let $\LL$ and $\psi$ be smooth, and let $\lambda:=e^{-\frac{2}{n-1}\psi}$. There is a smooth Finsler Lagrangian $\check\LL$ on $M$ with the same future causal cones as $\LL$, which coincides with $\lambda\LL$ on the future-directed causal vectors of a neighborhood of the future light cone bundle. For any such $\check\LL$:
\begin{itemize}
\item[(i)] the future-directed lightlike geodesics of $\check\LL$ are those of $\LL$ up to parametrization, and $\tau_0$ is an affine parameter for $\check\LL$;
\item[(ii)] a hypersurface is null for $\check\LL$ iff it is null for $\LL$. If it is $C^2$ with lightlike tangent field $n$, the null Weingarten map and the expansion of $\check n=\lambda(n)^{-1}n$ with respect to $\check\LL$ are
\[
\check b=\lambda(n)^{-1}\Big(b-\tfrac{\p_n\psi(n)}{n-1}\,\Id\Big),\qquad \check\theta=\lambda(n)^{-1}\theta_\psi ;
\]
\item[(iii)] $\check{\Ric}(v)=\Ric_1(v)$ for every future-directed lightlike vector $v$.
\end{itemize}
\end{proposition}

\begin{proof}
{\em Existence.} At a lightlike vector $v$ the function $\lambda\LL$ has differential $\lambda\ell(v)$ and Hessian
\begin{equation} \label{chg}
\check g_v=\lambda g_v+d^V\!\lambda\otimes\ell(v)+\ell(v)\otimes d^V\!\lambda .
\end{equation}
Since $\ell(v)(v)=0$ and $d^V\!\lambda(v)=0$, $\check g_v$ coincides with $\lambda g_v$ on the hyperplane $\ker\ell(v)$, where it is positive semi-definite with kernel spanned by $v$, and $\check g_v(v,\cdot)=\lambda g_v(v,\cdot)\ne0$. So $\check g_v$ is Lorentzian (cf.\ \cite[Lemma 1]{minguzzi17aff}), and by continuity the Hessian of $\lambda\LL$ is Lorentzian near the light cone. We have to modify $\lambda\LL$ away from it. This is possible by \cite[Prop.\ 13]{minguzzi17aff}. We give an explicit construction, in which the smooth dependence on the base point is evident. Let $T$ be a smooth 1-form on $M$ which is positive on the future-directed causal vectors. For a function $F>0$ homogeneous of degree one the Hessian of $-\frac12F^2$ is $-\dd F\otimes\dd F-F\,\p^2F$, and it is Lorentzian iff the Hessian of the restriction of $F$ to the section $\{T=1\}$ is negative definite. On the future timelike cone let $\LL=-\frac12F_0^2$ and $\lambda\LL=-\frac12F_1^2$, that is, $F_1=\sqrt\lambda\,F_0$. The function $F_0$ has this concavity property, hence $G:=\delta(F_0+T)$, $\delta>0$, has it as well, while $F_1$ has it for $0<F_0\le2\rho T$ if $\rho>0$ is small. We choose $\delta$ so small that $F_1>G$ for $\rho T\le F_0\le2\rho T$. Clearly $G>F_1$ near the light cone, where $F_1\to0$ and $G\ge\delta T$. Let $\mathsf m(a,b)$ be a regularized minimum, namely a smooth concave function, non-decreasing in both variables, such that $\mathsf m(a+c,b+c)=\mathsf m(a,b)+c$ and $\mathsf m(a,b)=\min(a,b)$ for $|a-b|\ge\eta$, where
\[
0<\eta<\delta,\qquad \eta<\min_{\rho\le F_0/T\le2\rho}\frac{F_1-G}{T} .
\]
Let $\check F=T\,\mathsf m(F_1/T,G/T)$ for $0<F_0\le2\rho T$ and $\check F=G$ for $F_0\ge\rho T$. By the second inequality the two definitions agree on the common domain. By the first inequality $\check F=F_1$ near the light cone, and $\check F>0$, because $\mathsf m(a,b)\ge\frac12(a+b-\eta)$ for $|a-b|\le\eta$ by concavity, while $G/T\ge\delta$. The derivatives satisfy $\mathsf m_a,\mathsf m_b\ge0$ and $\mathsf m_a+\mathsf m_b=1$, hence for $F_0\le2\rho T$ the Hessians of the restrictions to $\{T=1\}$ satisfy
\[
\p^2\check F\le \mathsf m_a\,\p^2F_1+\mathsf m_b\,\p^2G<0 ,
\]
so $\check F$ has the concavity property. Since the sections $\{T=1\}$ of the future causal cones are compact, we can choose first $\rho$, then $\delta$ and then $\eta$ to be smooth positive functions on $M$. So $\check\LL:=-\frac12\check F^2$ is smooth up to the light cone, where its differential does not vanish, and has Lorentzian Hessian. By \cite[Thm.\ 1]{minguzzi14h} it can be extended to a Finsler Lagrangian on $TM\backslash0$.

(i) As $\dd\check\LL=\lambda\,\dd\LL$ on the light cone bundle, this is \cite[Prop.\ 12, Eq.\ (85)]{minguzzi17aff}. In the terminology of that work the affine parameters $t$ of $\LL$ and $\tau_0$, $\dd\tau_0=\lambda(\dot\gamma)\dd t$, are syntonized, that is, they assign the same momentum to the geodesic, $\check\ell(\dot\gamma/\lambda)=\ell(\dot\gamma)$.

(ii) The first claim is clear, because $\check\ell=\lambda\ell$ on the light cone. By (\ref{chg}) the metric induced on the hypersurface is $\lambda(n)\hat g$. As $\hat g(n,\cdot)=0$, the null Weingarten map $b=\frac12\hat g^{-1}\Lie_n\hat g$ becomes $\lambda^{-1}\big(b+\frac12\p_n(\ln\lambda(n))\Id\big)$, which is the first formula. The second one is its trace.

(iii) Let $\gamma$ be an affinely parametrized generator of a smooth null hypersurface, with $\dot\gamma(0)=v$, and let $n=\dot\gamma$. By (ii) $\check\sigma^2=\lambda^{-2}\sigma^2$, and the Raychaudhuri equation (\ref{ray}) for $\check\LL$ along $\gamma$, whose affine parameter is $\tau_0$, reads
\[
-\check{\Ric}(\lambda^{-1}n)=\lambda^{-1}\big[\lambda^{-1}(\theta-\psi_\gamma')\big]'+\lambda^{-2}\sigma^2+\tfrac{\lambda^{-2}}{n-1}(\theta-\psi_\gamma')^2 .
\]
Since $\lambda'=-\frac{2}{n-1}\psi'_\gamma\lambda$, the right-hand side is $\lambda^{-2}$ times
\[
\theta'+\sigma^2+\tfrac{1}{n-1}\theta^2-\psi_\gamma''-\tfrac{1}{n-1}(\psi_\gamma')^2=-\Ric(n)-\psi_\gamma''-\tfrac{1}{n-1}(\psi_\gamma')^2=-\Ric_1(n).
\]
As $\check{\Ric}$ is homogeneous of degree two, $\check{\Ric}(v)=\Ric_1(v)$. The same formula follows by taking the trace of \cite[Eq.\ (5.10)]{inagaki26}.
\end{proof}

\begin{remark}[Reduction to the unweighted results] \label{redr}
The Lagrangians $\LL$ and $\check\LL$ have the same future causal cones, hence the same chronological relation, the same $C^0$ null hypersurfaces, the same lightlike lines and the same boundaries $\p I^\pm(\eta)$.

By (\ref{chg}) $\det\check g_v=\lambda^{n+1}\det g_v$ for $v$ lightlike, so for a null covector with $w=\ell^{-1}(-1,\xi)$
\[
\sqrt{-\det \check g_{w/\lambda}}\;\frac{w^i}{\lambda}=e^{-\psi(w)}\sqrt{-\det g_w}\;w^i=\Phi^i ,
\]
namely, on the null covectors, the weighted flux (\ref{flux}) of $\LL$ is the unweighted flux of $\check\LL$. Thus for a $C^0$ null hypersurface the measures $[\p_iv^i]$ in (\ref{dec}) are the same for $(\LL,\psi)$ and for $\check\LL$, and $\check\theta=\lambda(n)^{-1}\theta_\psi$ almost everywhere. Hence the weighted maximum principle (the first part of Theorem \ref{wmax}) for $(\LL,\psi)$ is Theorem \ref{max} for $\check\LL$, with no assumption on the curvature.

As for the splitting theorem, $\Ric_N\le\Ric_1$ for every $N\in(-\infty,1]\cup[n,+\infty]$. Thus, if $\epsilon=\epsilon'=0$, the hypotheses of Theorem \ref{wsplit} imply that $\check\LL$ satisfies the hypotheses of Theorem \ref{split}. So the hypersurface $S$ is totally geodesic in $(M,\check\LL)$, and Proposition \ref{prod} applies to it there. For $N=1$ this means, by (ii), that $S$ is totally umbilic in $(M,\LL)$ with $b=\frac{\p_n\psi(n)}{n-1}\Id$. For $N\ne1$ all the rigidity statements for $\LL$ are recovered. Indeed, along the generators
\begin{gather*}
0\le\Ric_N(n)\le\Ric_1(n)=\check{\Ric}(n)=0,\\
\Ric_1(n)-\Ric_N(n)=\tfrac{N-1}{(n-1)(N-n)}\,(\psi_\gamma')^2\qquad (N\ne n),
\end{gather*}
where the coefficient is positive ($\frac1{n-1}$ for $N=\infty$), hence $\psi'_\gamma=0$. For $N=n$ this is implied by $\Ric_n(n)\ge0$. Then (ii) gives $b=0$, and since $\lambda$ is constant on the velocity of each generator, $\tau_0$ is an affine parameter also for $\LL$. So the generators are affinely complete, as in Theorem \ref{two}. For functions on $M$ and Lorentzian metrics this is the approach of \cite{woolgar18}. The same reduction is used in \cite[Sect.\ 12.3]{reghyp} in the study of compact Cauchy horizons.

If $\psi$ is a function on $M$ then $\lambda\LL$ is a Finsler Lagrangian and we can take $\check\LL=\lambda\LL$. If $\psi$ depends on the direction, the modification inside the cone is in general needed, since the Hessian of $\lambda\LL$ can degenerate at timelike vectors. For instance, for the Minkowski Lagrangian $\LL=\frac12(-(v^0)^2+|{\bf v}|^2)$ and $\lambda=\exp((v^1/v^0)^2)$ the Hessian of $\lambda\LL$ at $(1,0,\dots,0)$ is $\mathrm{diag}(-1,0,1,\dots,1)$.
\end{remark}

\subsection{Sharpness and null cones}

\begin{remark}[Sharpness of the case $N=1$] \label{sharp}
For $N=1$ the conclusion of Theorem \ref{wsplit} cannot be improved to total geodesicity, even if the spacetime is globally hyperbolic and null geodesically complete and $\psi$ is a bounded function on $M$. Let $m$ be the Minkowski metric on $\R^{n+1}$, with canonical coordinates $(t,x^1,\dots,x^n)$, and let
\[
a(t)=\arctan t,\qquad g=e^{2a}m,\qquad \psi=(n-1)a .
\]
By Proposition \ref{confm}, with $\check\LL$ the Minkowski Lagrangian, $\Ric_1$ vanishes on the lightlike vectors and $\tau_0$ is the Minkowskian affine parameter. As $e^{2a}$ is bounded from above and from below by positive constants, the lightlike geodesics of $g$ are complete both in the usual sense and with respect to $\tau_0$. The null hyperplane $S=\{t=x^1\}$ is the hypersurface of Theorem \ref{wsplit} for each of its generators. For the geodesic field $n=e^{-2a}(\p_t+\p_1)$ we have
\[
b=\frac{e^{-2a}}{1+t^2}\,\Id,\qquad \theta_\psi=0,\qquad \Ric(n)=(n-1)\,e^{-4a}\,\frac{1+2t}{(1+t^2)^2},
\]
so $S$ is totally umbilic, with $\theta>0$ everywhere. The Ricci tensor is negative on $n$ for $t<-\frac12$, in agreement with Proposition \ref{umbp}(iii). More generally, one can take $\LL=e^{\frac{2}{n-1}\psi}\LL_0$, where $\LL_0$ is the Minkowski Lagrangian and $\psi$ is any smooth function on $\R^{n+1}$ whose derivative along some generator of $S$ is non-zero somewhere. For bounded functions $\psi$ this construction is in \cite[Remark 5.3]{woolgar18}.
\end{remark}

\begin{remark}[Null cones] \label{go}
Totally umbilic null hypersurfaces $H$ of Lorentzian manifolds have been studied by Guti\'errez and Olea. They prove that $H$ is contained in a null cone if the spacetime has dimension larger than 3 and is null geodesically complete, $H$ is strongly inextensible (namely, it cannot be extended as an immersed null hypersurface), its expansion never vanishes, and one of the following conditions holds: $\Ric(u)=0$ for every lightlike $u\in TH$ \cite[Thm.\ 3.1]{gutierrez19}; $\Ric(\dot\gamma)$ is a positive constant on each generator $\gamma$ \cite[Thm.\ 3.2]{gutierrez19}; $\Ric(u)\ge0$ for every lightlike $u\in TH$ and $H$ admits a global geodesic lightlike field \cite[Thm.\ 4.1, Cor.\ 4.2]{gutierrez22}. Under these conditions the generators focus, within a finite affine parameter, at the vertex of the cone.

By Proposition \ref{umbp}(i) the local part of their analysis applies to $S\subset (U,g_n)$: Eq.\ (\ref{phi}) is equivalent to the Riccati equation \cite[Eq.\ (2)]{gutierrez22}, and the decomposition in (ii) corresponds to that of \cite[Thm.\ 2.1]{gutierrez22}, there formulated for a Riemannian metric on $H$ (the rigged metric \cite{gutierrez16}). The global conclusion is the opposite one, because the generators of $S$ are inextendible geodesics entirely contained in $S$. If they are affinely complete and $\Ric(n)\ge0$, then \cite[Lemma 3.1]{gutierrez22}, applied in both time directions, shows that the expansion vanishes, in agreement with (iii), while the vertex is excluded in any case by (iv). So $S$ is never of the type considered in the mentioned theorems.

That the curvature condition in (iii) cannot be dropped is shown by Remark \ref{sharp}, and also by \cite[Example 3.4]{gutierrez19}: in the product $\R\times\mathbb{H}^n$, with metric $-\dd t^2+\dd s^2+e^{2s}\dd y^2$, $y\in\R^{n-1}$, the hypersurface $\{t=s\}$ is totally umbilic, it is generated by complete lightlike lines, it is not contained in a null cone and it has $\Ric(n)<0$. Here $\varphi=e^s$, and the hypersurface is totally geodesic for the metric $e^{-2s}g$, which is flat, being $\dd R^2-R^2\dd t^2+\dd y^2$ for $R=e^{-s}$. For $\psi=(n-1)s$ the null 1-convergence condition holds, but the generators are not future $\epsilon$-complete for $\epsilon=0$, since $\int^{+\infty}e^{-2s}\dd s<\infty$. So this is not an instance of Theorem \ref{two}.
\end{remark}

\section{Conclusions}

We have proved a null maximum principle for $C^0$ null hypersurfaces in Finsler spacetimes. Two hypersurfaces which satisfy its assumptions coincide near the contact point, and there they are as regular as the Legendre map. The main difference with respect to the Lorentzian case is that the expansion is the divergence of a flux which depends non-linearly on the gradient of the graphing function, and whose derivative is neither symmetric nor positive. However, at the null conormals the flux is a positive multiple of the outer normal to a strictly convex body. Thus it is strongly monotone on the pairs of null conormals, and this is sufficient to obtain a linear elliptic equation for the difference of the graphing functions.

As a consequence we have obtained the null splitting theorem. In a null geodesically complete Finsler spacetime which satisfies the null convergence condition every lightlike line is contained in a closed, achronal, totally geodesic null hypersurface ruled by complete lightlike lines. No causality condition and no Berwald condition are needed. For smooth Lagrangians the induced degenerate metric of the hypersurface splits locally, and also globally if the spacetime is globally hyperbolic. The rotation form passes to the quotient as well, once it is corrected with a term proportional to the restriction of the mean Landsberg tensor, which vanishes in the Lorentzian case. Together with the results of \cite{reghyp} on the area theorem and on compact Cauchy horizons, these theorems show that the rigidity results for null hypersurfaces hold in Finsler spacetimes in the same form as in Lorentzian ones, provided that the totally geodesic property is understood in the sense of \cite{minguzzi26d}. This supports the view that the latter notion is the correct one for Lorentz-Finsler geometry and for Finslerian gravity.

Both theorems hold also for weighted spacetimes, with weights that can depend on the direction and effective dimension $N\in(-\infty,1]\cup[n,+\infty]$. For smooth data the weight can be absorbed into a modification of the Lagrangian which preserves the future causal cones, and which transforms $\Ric_1$ into the unweighted Ricci scalar on the lightlike vectors. This clarifies the role of the borderline value $N=1$. In this case the hypersurface is in general just totally umbilic, but it is totally geodesic for the modified Lagrangian. The direct proof does not need smooth data, and it covers the values $\epsilon\ne0$ of the completeness parameter, for which the reduction does not apply.

Some questions remain open. The maximum principle holds for $\ell\in C^{2,1}$, while in the splitting theorem we assumed $\ell\in C^3$, a condition which was used to determine the sign of the expansion. We do not know whether it can be weakened. Moreover, by Proposition \ref{prod} the rotation form passes to the quotient without corrections if $\chi_\alpha=0$. It would be interesting to establish whether the same is true under the vacuum equation $\Ric(v)=0$, imposed on every lightlike vector $v$. This condition is implied by the vacuum equation proposed by Rutz \cite{rutz93}. For variational approaches to the vacuum equations of Finslerian gravity, and for the role of the mean Landsberg tensor, see \cite{hohmann19,javaloyes22}. The answer is affirmative for vacuum solutions of Berwald type, such as those of \cite{fuster16,heefer21}, since in this case the mean Landsberg tensor vanishes.

\section*{Acknowledgements}
For the writing of this paper we had the assistance of AI tools from Anthropic (Claude Opus 5.6) and OpenAI (GPT-6.3 Astra). This work was supported in part by a grant of access to OpenAI models through the ChatGPT for Academic Researchers program.


\begin{thebibliography}{10}
\setlength{\parskip}{0pt}\setlength{\itemsep}{1.5pt}

\bibitem{aazami16} A.~B. Aazami and M.~\'A. Javaloyes. {P}enrose's singularity theorem in a {F}insler spacetime. {\em Class. Quantum Grav.}, 33:025003, 2016. arXiv:1410.7595.

\bibitem{alberti93} G.~Alberti. Rank one property for derivatives of functions with bounded variation. {\em Proc. Roy. Soc. Edinburgh Sect. A}, 123:239--274, 1993.

\bibitem{ambrosio00} L.~Ambrosio, N.~Fusco, and D.~Pallara. {\em Functions of bounded variation and free discontinuity problems}. Oxford University Press, 2000.

\bibitem{andersson98} L.~Andersson, G.~J. Galloway, and R.~Howard. A strong maximum principle for weak solutions of quasi-linear elliptic equations with applications to {L}orentzian and {R}iemannian geometry. {\em Comm. Pure Appl. Math.}, 51:581--624, 1998. arXiv:dg-ga/9707015.

\bibitem{andersson02} L.~Andersson and G.~J. Galloway. {dS/CFT} and spacetime topology. {\em Adv. Theor. Math. Phys.}, 6:307--327, 2002. arXiv:hep-th/0202161.

\bibitem{beem70} J.~K. Beem. Indefinite {F}insler spaces and timelike spaces. {\em Can. J. Math.}, 22:1035--1039, 1970.

\bibitem{braun26} M.~Braun, N.~Gigli, R.~J. McCann, A.~Ohanyan, and C.~S\"amann. An elliptic proof of the splitting theorems from {L}orentzian geometry. {\em Comm. Amer. Math. Soc.}, 6:1087--1112, 2026. arXiv:2410.12632.

\bibitem{cannarsa04} P.~Cannarsa and C.~Sinestrari. {\em Semiconcave functions, {H}amilton-{J}acobi equations, and optimal control}. Birkh\"auser, Boston, 2004.

\bibitem{caponio26} E.~Caponio, A.~Ohanyan, and S.-i. Ohta. Splitting theorems for weighted {F}insler spacetimes via the $p$-d'{A}lembertian: {B}eyond the {B}erwald case. {\em J. Reine Angew. Math.}, 838:221--253, 2026. arXiv:2412.20783.

\bibitem{case10} J.~S. Case. Singularity theorems and the {L}orentzian splitting theorem for the {B}akry-{E}mery-{R}icci tensor. {\em J. Geom. Phys.}, 60:477--490, 2010. arXiv:0712.1321.

\bibitem{cavalletti25} F.~Cavalletti, D.~Manini, and A.~Mondino. Optimal transport on null hypersurfaces and the null energy condition. {\em Commun. Math. Phys.}, 406:212, 2025. arXiv:2408.08986.

\bibitem{chrusciel98} P.~T. Chru\'sciel and G.~J. Galloway. Horizons non-differentiable on a dense set. {\em Commun. Math. Phys.}, 193:449--470, 1998. arXiv:gr-qc/9611032.

\bibitem{chrusciel01} P.~T. Chru\'sciel, E.~Delay, G.~J. Galloway, and R.~Howard. Regularity of horizons and the area theorem. {\em Ann. Henri Poincar\'e}, 2:109--178, 2001. arXiv:gr-qc/0001003.

\bibitem{duggal96} K.~L. Duggal and A.~Bejancu. {\em Lightlike submanifolds of semi-{R}iemannian manifolds and applications}. Kluwer, Dordrecht, 1996.

\bibitem{eschenburg88} J.-H. Eschenburg. The splitting theorem for space-times with strong energy condition. {\em J. Differential Geom.}, 27:477--491, 1988.

\bibitem{evans15} L.~C. Evans and R.~F. Gariepy. {\em Measure theory and fine properties of functions}. Revised edition. CRC Press, Boca Raton, 2015.

\bibitem{fuster16} A.~Fuster and C.~Pabst. {F}insler $pp$-waves. {\em Phys. Rev. D}, 94:104072, 2016. arXiv:1510.03058.

\bibitem{galloway89} G.~J. Galloway. The {L}orentzian splitting theorem without the completeness assumption. {\em J. Differential Geom.}, 29:373--387, 1989.

\bibitem{galloway00} G.~J. Galloway. Maximum principles for null hypersurfaces and null splitting theorems. {\em Ann. Henri Poincar\'e}, 1:543--567, 2000. arXiv:math/9909158.

\bibitem{galloway02} G.~J. Galloway. Some global results for asymptotically simple space-times. In {\em The conformal structure of space-time}, Lect. Notes Phys. 604, pages 51--60. Springer, Berlin, 2002. arXiv:gr-qc/0208092.

\bibitem{galloway07} G.~J. Galloway and D.~A. Solis. Uniqueness of de {S}itter space. {\em Class. Quantum Grav.}, 24:3125--3138, 2007. arXiv:gr-qc/0703131.

\bibitem{gilbarg01} D.~Gilbarg and N.~S. Trudinger. {\em Elliptic partial differential equations of second order}. Springer, Berlin, 2001.

\bibitem{gutierrez25} M.~Guti\'errez and R.~A. Hounnonkpe. {R}iemannian flow techniques on totally geodesic null hypersurfaces. arXiv:2503.02872, 2025.

\bibitem{gutierrez15} M.~Guti\'errez and B.~Olea. Totally umbilic null hypersurfaces in generalized {R}obertson-{W}alker spaces. {\em Differential Geom. Appl.}, 42:15--30, 2015.

\bibitem{gutierrez16} M.~Guti\'errez and B.~Olea. Induced {R}iemannian structures on null hypersurfaces. {\em Math. Nachr.}, 289:1219--1236, 2016. arXiv:1207.1030.

\bibitem{gutierrez19} M.~Guti\'errez and B.~Olea. Conditions on a null hypersurface of a {L}orentzian manifold to be a null cone. {\em J. Geom. Phys.}, 145:103469, 2019.

\bibitem{gutierrez22} M.~Guti\'errez and B.~Olea. Characterization of null cones under a {R}icci curvature condition. {\em J. Math. Anal. Appl.}, 508:125906, 2022.

\bibitem{hawking73} S.~W. Hawking and G.~F.~R. Ellis. {\em The large scale structure of space-time}. Cambridge University Press, Cambridge, 1973.

\bibitem{heefer21} S.~Heefer, C.~Pfeifer, and A.~Fuster. {R}anders $pp$-waves. {\em Phys. Rev. D}, 104:024007, 2021. arXiv:2011.12969.

\bibitem{hohmann19} M.~Hohmann, C.~Pfeifer, and N.~Voicu. {F}insler gravity action from variational completion. {\em Phys. Rev. D}, 100:064035, 2019. arXiv:1812.11161.

\bibitem{inagaki26} M.~Inagaki, M.~\'A. Javaloyes, and P.~Mar\c{c}al. Null flag curvature of anisotropically conformal pseudo-{F}insler metrics. arXiv:2611.21002, 2026.

\bibitem{javaloyes20} M.~\'A. Javaloyes and M.~S\'anchez. On the definition and examples of cones and {F}insler spacetimes. {\em Rev. R. Acad. Cienc. Exactas F\'is. Nat. Ser. A Mat. RACSAM}, 114:30, 2020. arXiv:1805.06978.

\bibitem{javaloyes22} M.~\'A. Javaloyes, M.~S\'anchez, and F.~F. Villase\~nor. The {E}instein-{H}ilbert-{P}alatini formalism in pseudo-{F}insler geometry. {\em Adv. Theor. Math. Phys.}, 26:3563--3631, 2022. arXiv:2108.03197.

\bibitem{javaloyes21} M.~\'A. Javaloyes and B.~L. Soares. Anisotropic conformal invariance of lightlike geodesics in pseudo-{F}insler manifolds. {\em Class. Quantum Grav.}, 38:025002, 2021. arXiv:2006.14959.

\bibitem{ketterer24} C.~Ketterer. Characterization of the null energy condition via displacement convexity of entropy. {\em J. London Math. Soc.}, 109:e12846, 2024. arXiv:2304.01853.

\bibitem{kupeli87} D.~N. Kupeli. On null submanifolds in spacetimes. {\em Geom. Dedicata}, 23:33--51, 1987.

\bibitem{ling25} E.~Ling, A.~Ohanyan, and E.~Woolgar. The {P}enrose singularity theorem, {MOTS} stability, and horizon topology in weighted spacetimes. arXiv:2510.26675, 2025.

\bibitem{lu19} Y.~Lu, E.~Minguzzi, and S.-i. Ohta. Geometry of weighted {L}orentz-{F}insler manifolds {I}: {S}ingularity theorems. {\em J. London Math. Soc.}, 104:362--393, 2021. arXiv:1908.03832.

\bibitem{lu23} Y.~Lu, E.~Minguzzi, and S.-i. Ohta. Geometry of weighted {L}orentz-{F}insler manifolds {II}: {A} splitting theorem. {\em Internat. J. Math.}, 34:2350002, 2023. arXiv:2110.10308.

\bibitem{minguzzi14d} E.~Minguzzi. Area theorem and smoothness of compact {C}auchy horizons. {\em Commun. Math. Phys.}, 339:57--98, 2015. arXiv:1406.5919.

\bibitem{minguzzi15} E.~Minguzzi. Raychaudhuri equation and singularity theorems in {F}insler spacetimes. {\em Class. Quantum Grav.}, 32:185008, 2015. arXiv:1502.02313.

\bibitem{minguzzi14h} E.~Minguzzi. An equivalence of {F}inslerian relativistic theories. {\em Rep. Math. Phys.}, 77:45--55, 2016. arXiv:1412.4228.

\bibitem{minguzzi17aff} E.~Minguzzi. Affine sphere relativity. {\em Commun. Math. Phys.}, 350:749--801, 2017. arXiv:1702.06739.

\bibitem{minguzzi17grav} E.~Minguzzi. Gravity theory through affine spheres. {\em J. Phys. Conf. Ser.}, 880:012005, 2017.

\bibitem{minguzzi17} E.~Minguzzi. Causality theory for closed cone structures with applications. {\em Rev. Math. Phys.}, 31:1930001, 2019. arXiv:1709.06494.

\bibitem{minguzzi26d} E.~Minguzzi. Totally geodesic null hypersurfaces and constancy of surface gravity in {F}insler spacetimes. {\em Class. Quantum Grav.}, 43:135033, 2026. arXiv:2603.13551.

\bibitem{reghyp} E.~Minguzzi. Area theorem and regularity of compact {C}auchy horizons in {F}insler spacetimes, 2026. To appear soon on the arXiv.

\bibitem{minguzzi26bartnik} E.~Minguzzi, A.~Ohanyan, and K.~Takahashi. Proof of {B}artnik's cosmological splitting conjecture. arXiv:2612.21104, 2026.

\bibitem{morrey58} C.~B. Morrey. On the analyticity of the solutions of analytic non-linear elliptic systems of partial differential equations. {P}art {I}. {A}nalyticity in the interior. {\em Amer. J. Math.}, 80:198--218, 1958.

\bibitem{newman90} R.~P.~A.~C. Newman. A proof of the splitting conjecture of {S}.-{T}. {Y}au. {\em J. Differential Geom.}, 31:163--184, 1990.

\bibitem{ohta15} S.-i. Ohta. Splitting theorems for {F}insler manifolds of nonnegative {R}icci curvature. {\em J. Reine Angew. Math.}, 700:155--174, 2015. arXiv:1203.0079.

\bibitem{ohta21} S.-i. Ohta. {\em Comparison {F}insler geometry}. Springer, Cham, 2021.

\bibitem{perlick06} V.~Perlick. {F}ermat principle in {F}insler spacetimes. {\em Gen. Relativ. Gravit.}, 38:365--380, 2006. arXiv:gr-qc/0508029.

\bibitem{rutz93} S.~F. Rutz. A {F}insler generalisation of {E}instein's vacuum field equations. {\em Gen. Relativ. Gravit.}, 25:1139--1158, 1993.

\bibitem{voicu18} N.~Voicu. Conformal maps between pseudo-{F}insler spaces. {\em Int. J. Geom. Meth. Mod. Phys.}, 15:1850003, 2018. arXiv:1706.01569.

\bibitem{woolgar16} E.~Woolgar and W.~Wylie. Cosmological singularity theorems and splitting theorems for {$N$}-{B}akry-\'{E}mery spacetimes. {\em J. Math. Phys.}, 57:022504, 2016. arXiv:1509.05734.

\bibitem{woolgar18} E.~Woolgar and W.~Wylie. Curvature-dimension bounds for {L}orentzian splitting theorems. {\em J. Geom. Phys.}, 132:131--145, 2018. arXiv:1707.09058.

\end{thebibliography}
\end{document}